\documentclass{article}

\usepackage{arxiv}
\usepackage[utf8]{inputenc}
\usepackage[T1]{fontenc}
\usepackage{newtxtext}
\IfFileExists{ts1-qtmr.tfm}{}{}
\IfFileExists{t1qhv.fd}{}{}
\usepackage{url}
\usepackage{booktabs}
\usepackage{amsmath,amssymb,amsfonts}
\usepackage{bm}
\usepackage{nicefrac}
\usepackage{microtype}
\usepackage{graphicx}
\usepackage[numbers,sort&compress]{natbib}
\usepackage[english]{babel}
\usepackage{array}
\usepackage{xcolor}
\usepackage{siunitx}
\usepackage{upgreek}
\usepackage{hyperref}
\usepackage{doi}

\let\M\ensuremath
\newcommand*{\Q}[2]{\M{#1\,\text{#2}}}
\newcommand*{\aQ}[2]{\mbox{$\approx\!#1$\,#2}}
\DeclareMathOperator{\Exp}{Exp}

\newcommand*{\tisf}{Ti--6Al--4V}
\newcommand{\dg}{diffractogram}
\newcommand{\dgs}{diffractograms}

\newcommand{\bTi}{\(\upbeta\)-Ti}

\newcommand{\aSF}{\(\upalpha\)-Ti64}
\newcommand{\bSF}{\(\upbeta\)-Ti64}
\newcommand{\gSS}{\(\upgamma\)-(Fe--18Cr--12Ni)}
\newcommand*{\eg}{e.\,g.}
\newcommand*{\etc}{etc}
\newcommand*{\ie}{i.\,e.}
\newcommand*{\etal}{\emph{et al.}}

\newcommand{\rwp}{\(R_\text{wp}\)}
\newcommand{\Fig}[2][]{Fig#1~\ref{fig:#2}}
\newcommand{\Figure}[2][]{Figure#1~\ref{fig:#2}}

\newcommand{\Equation}[2][]{Equation#1~(\ref{eq:#2})}
\newcommand*{\lo}[1]{$_{\text{#1}}$}
\newcommand*{\hi}[1]{$^{\text{#1}}$}

\newcommand*{\mlo}[1]{$_{#1}$}

\newcommand{\ourtitle}{Automated Diffractometry Through Neuro--Symbolic Synergy}

\title{\ourtitle}

\author{
	\href{https://orcid.org/0000-0002-0593-5222}{\includegraphics[scale=0.06]{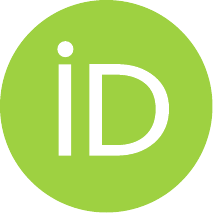}\hspace{1mm}Redad Mehdi}\thanks{Corresponding authors.} \\
	Materials Science and Engineering\\
	Case Western Reserve University\\
	Cleveland, OH \\
	\texttt{redad.mehdi@case.edu} \\
	\And
	\href{https://orcid.org/0000-0001-5052-8012}{\includegraphics[scale=0.06]{orcid.pdf}\hspace{1mm}Matthew A. Willard} \\
	Materials Science and Engineering\\
	Case Western Reserve University\\
	Cleveland, OH\\
	\texttt{matthew.willard@case.edu} \\
	\And
	\href{https://orcid.org/0000-0002-6162-0532}{\includegraphics[scale=0.06]{orcid.pdf}\hspace{1mm}Roger H. French} \\
	Materials Science and Engineering\\
	Case Western Reserve University\\
	Cleveland, OH\\
	\texttt{roger.french@case.edu} \\
	\And
	\href{https://orcid.org/0000-0002-4823-2041}{\includegraphics[scale=0.06]{orcid.pdf}\hspace{1mm}Frank Ernst} \\
	Materials Science and Engineering\\
	Case Western Reserve University\\
	Cleveland, OH\\
	\texttt{frank.ernst@case.edu} \\
	\And
	\href{https://orcid.org/0000-0002-5071-9684}{\includegraphics[scale=0.06]{orcid.pdf}\hspace{1mm}Ozan Dernek}\footnotemark[1] \\
	Materials Science and Engineering\\
	Case Western Reserve University\\
	Cleveland, OH\\
	\texttt{ozan.dernek@case.edu} \\
}
\date{}

\hypersetup{
pdftitle={\ourtitle},
pdfsubject={Machine learning for X-ray diffractometry},
pdfauthor={Redad Mehdi, Matthew A. Willard, Roger H. French, Frank Ernst, Ozan Dernek},
pdfkeywords={X-ray Diffractometry, Powder Diffraction, Rietveld Refinement, Machine Learning, Neural Networks, Neuro-symbolic AI, Physics-informed Machine learning, Ti-6Al-4V}}

\begin{document}


\maketitle

\begin{abstract}
For automated evaluation of \dgs, can a machine be effectively trained exclusively on \emph{simulated} \dgs~-- without a single experimental labeled frame? We hypothesize that high performance~-- comparable to conventional Rietveld refinement~-- can be accomplished by combining machine learning of neural networks with a \emph{physical} model~-- synergistically, such that the combination achieves more than either part alone. A neural network is fast, but does not check the \dgs\ that its predicted parameters imply. A physical model can predict \dgs\ and perform refinement of parameters, but needs starting values for them. To combine these strengths, we build a synergistic \emph{neuro--symbolic} model. Its neural network (the encoder), trained exclusively on \emph{simulated} \dgs, predicts the physical parameters of \dgs. Each simulated \dg\ is captured in an ontology-grounded causal knowledge graph alongside its forward-model parameters. Its physical~-- or ``symbolic''~-- model (the decoder) calculates \dgs\ from these parameters, using a differentiable transcription of the equations underlying the Rietveld analysis software GSAS-II. To explore this approach, we use 2D synchrotron \dgs\ of \tisf. From the mismatch between real and calculated \dgs, we quantify the relative error contribution of the neural network encoder and the symbolic decoder (physical model). The mismatch also serves as a label-independent training signal, enabling the neural network to adapt to real \dgs\ until it fits them as well as a reference provided by Rietveld refinement. Training with the symbolic decoder also makes the neural-network encoder's predictions more accurate than training on labels alone. When a conventional refinement is still preferred, starting it from the encoder's predictions makes it converge fast. Our results not only support the above hypothesis, but also provide a deeper understanding: The ``symbolic'' (physical) model makes the neural network's predictions verifiable and enables it to learn from unlabeled data. The neural network, on the other hand, provides the physical model with start values for every frame. With the symbolic-model decoder, the neural-network encoder must also predict parameters that reconstruct the \dg\ itself through the forward physics, directly penalizing unphysical parameter combinations whose Bragg peak positions, widths, or intensities fail to match the pattern. This synergy enables automated analysis of large (e.g. in-situ synchrotron) \dg\ data sets without refining a single \dg\ ``by hand.''
\end{abstract}


\section*{Introduction}\label{sec:intro}

The recent advances of AI (artificial intelligence) and ML (machine learning) provide outstanding opportunities for advancing materials science and engineering. One significant area of interest is automated diffractometry, \ie\ evaluation of \dgs (diffraction patterns). This is especially true for scenarios that produce large sets of diffractograms. For example, in-situ XRD (X-ray diffractometry) of alloy deposition during additive manufacturing, heat treatment, or deformation can trace rapidly proceeding phase formation during solidification, solid--solid phase transformations, or evolution of microstructure and texture. Capturing these processes often requires acquiring \dgs\ at a high rate over an extended period of time. Building on earlier in-situ synchrotron studies of additively manufactured \tisf~\cite{brown-2021}, the experiment analyzed in this work~\cite{lados-2025}, for example, recorded \(10^5\) frames during 15 heat treatments of the titanium alloy \tisf, ten frames every few seconds throughout each heat treatment (Methods). This high rate is needed because of high atom mobility at elevated temperature, enabling phase formation or transformation to proceed at correspondingly high rates. To fully exploit the time resolution, however, every single one of the acquired \dgs\ has to be analyzed.

\begin{figure}
    \centering
    \includegraphics[width=0.99\linewidth]{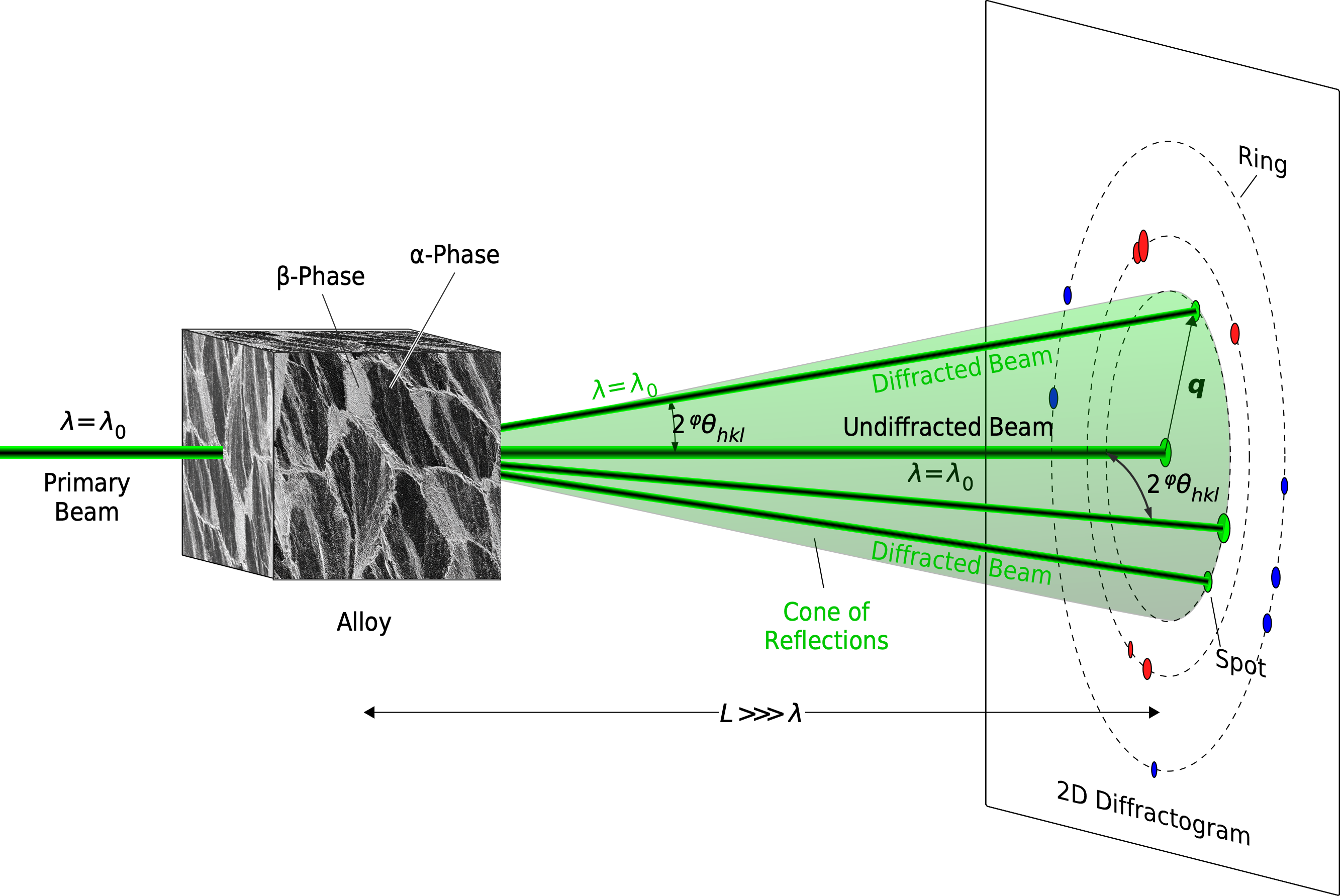}
    \caption{Diffraction of a primary X-ray beam under the conditions of a synchrotron experiment..}
    \label{fig:Ti64-XRD}
  \end{figure}

  \Figure{Ti64-XRD} illustrates the condition of X-ray diffraction under synchrotron conditions. A highly monochromatic primary beam with mean wavelength \(\lambda=\lambda_0\) transverse the specimen, \eg\ polycrystalline \tisf. The \dg\ is a 2D intensity map \(I[\bm{q}]\), where \(\bm{q}\) designates the ``diffraction vector,'' \ie\ the difference \(\bm{q}:=\bm{k}-\bm{k_0}\) between the wave vector \(\bm{k}\) of the diffracted beam and the wave vector \(\bm{k_0}\) of the primary beam, where both vectors point in the direction of the respective beam and have equal lengths: \(||\bm{k}||=||\bm{k_0}||=\lambda^{-1}\). The main features of the \dg\ can be understood by assuming that the lattice planes of crystalline grains in the specimen can ``reflect'' the primary beam, leaving the wavelength \(\lambda=\lambda_0\) unchanged. However, since this ``reflection'' is actually an outcome of \emph{diffraction}, it only works when the primary beam impinges under the angle \(\theta =\ ^{\varphi}\!\theta_{hkl}\), where
\begin{eqnarray}
  ^{\varphi}\theta_{hkl} & = & \frac{\lambda_0}{2\,^{\varphi}d_{hkl}}
\end{eqnarray}
and \(^{\varphi}d_{hkl}\) denotes the spacing of the respective lattice planes, characterized by their Miller indices \(hkl\), in a crystalline phase \(\varphi\).
This is the usual Bragg condition \(\lambda=2\,d_{hkl}\,\text{Sin}[\theta]\) adapted for \(\lambda\ll ^{\varphi}d_{hkl}\) and correspondingly small \(\theta\), such that the small-angle approximation \(\text{Sin}[\theta]=\theta\) holds. Consequently, \(||\bm{q}|| = 2\,^{\varphi}\theta_{hkl}/\lambda_0 = 1/\,^{\varphi}d_{hkl}\), and the ring radius on the detector is \(R = L\,2\,^{\varphi}\theta_{hkl}\), where \(L\) is the specimen--detector distance or ``camera length.''

Small deviations of \(\theta\) from \(^{\varphi}\theta_{hkl}\) can still produce~-- reduced~--  reflected intensity owing to small grain size (\(d_{hkl}\) less ``well defined''), imperfect monochromaticity (\(\lambda\) spread around \(\lambda_0\)), or finite beam divergence.

Depending on the distribution of grain orientations in the specimen, lattice planes with spacing \(^{\varphi}d_{hkl}\) of a given crystalline phase can produce reflections into different directions, but always making an angle \(\theta_{hkl}\) with the primary-beam direction. The reflection directions of the planes \(\{hkl\}\), therefore, fall on a cone with opening angle \(2\,^{\varphi}\theta_{hkl}\) (\Fig{Ti64-XRD}). On the 2D detector, the reflections from planes with a given spacing \(^{\varphi}d_{hkl}\) fall on a ring. In a simple model, the entire \dg\ can be decomposed into a discrete set rings of reflections, where each ring represents a specific plane spacing \(^{\varphi}d_{hkl} = \lambda_0 L/R\) of a specific crystalline phase \(\varphi\). \(R\) denotes the ring radius.

In \Fig{Ti64-XRD}, for example, the green spots all belong to a specific plane spacing \(^{\varphi}d_{hkl}\) of a specific crystalline phase \(\varphi\), while the red and blue spots belong to different lattice plane spacings and / or phases. The size of the spots increases with increasing volume of the reflecting grain and decreases with increasing deviation of \(\theta\) from \(^{\varphi}\theta_{hkl}\). 

In reality, a \dg\ does not exclusively consist of ``spots'': There are also shoulders, and there is diffuse intensity. This has the following reason: If the specimen were imaged by a (hypothetical X-ray) lens, the wave function of the electromagnetic wave in the plane of the \dg\ and the plane of the image would be related by a \emph{lossless} transformation called FT (Fourier transform). As both the image and the \dg\ constitute \emph{intensity} distributions, rather than (complex-valued) wave amplitude distributions, some information is lost, and the intensity distributions cannot be directly converted into each other. Nevertheless, if the image showed components of the specimen microstructure, \eg\ grains of different volumes, this information would also appear in the \dg, in this case as \emph{shoulders} to the grain's spots. These shoulders correspond to the FT intensity of the grain's ``shape function.'' For example, while a large reflecting grain would generate rather sharp spots, a small reflecting grain would generate more diffuse spots. All other components of the microstructure \eg\ extended structural defects (stacking faults, dislocations), also lead to diffracted intensity between the spots/rings that represent the hypothetically perfectly sharp lattice plane spacings of ``infinitely'' extended and structurally perfect crystals.

Consequently, assessing information on components of the microstructure requires to evaluate diffracted intensity \emph{between} the spots as well. Since \dgs\ constitute wave-intensity distributions, rather than wave-amplitude distributions, as mentioned before, information is lost and \dgs\ cannot be directly converted to images. To solve this so-called ``inverse'' problem, an approximate model needs to be constructed for the specimen structure. Then, with a suitable physical model, the \dg\ that this model structure \emph{would} generate can be calculated and quantitatively compared with the experimental \dg. Subsequently, parameters of the model, including atom positions, defect, characteristics \etc\ can be adjusted to optimize the match between the \dg\ of the model and the experimental \dg. This iterative process of varying structural parameters of the model to successively optimize the match to the experimental diffractogram is called ``(structure) refinement.'' The ``match'' is often quantified by the point-wise / pixel-wise sum of squared pixel-intensity differences. This ``least-squares'' approach is arbitrary, and choosing \eg\ the 4\hi{th} power of the differences instead of the 2\hi{nd} power will yield different results. Moreover, the ``losslessness'' of the FT implies that the \dg\ generally is as complex as the real microstructure. As much as it is impossible to set up a model that includes every aspect of a real microstructure, it is impossible to model the resulting \dg\ ``perfectly.'' The instrument parameters cannot be modeled perfectly, either. Consequently, there will always be a ``residual discrepancy'' between even the best modeled/calculated \dg\ and the real \dg. The larger this residual discrepancy, the larger will be the uncertainty / error limits for the underlying refined model \cite{Hofmann-1994-205,Ernst-1997-469}.

For X-ray diffractometry, Rietveld~\cite{rietveld-1969} introduced structure refinement considering intensities between peak centers and the impact of structural parameters on peak shape. A Rietveld refinement calculates a \dg\ from a ``physical'' real-space model of the specimen and the instrument and varies the parameters of this model, \eg\ lattice parameters, phase fractions, and peak widths, until the weighted sum of squared differences between the calculated and the measured intensities reaches its minimum. Even at this minimum, the calculated \dg\ does not match the measured one exactly, since no model contains every effect present in a real experiment. The remaining difference, the ``residual discrepancy'' \cite{Ernst-1997-469} or ``residual misfit,'' is commonly reported as the ``weighted-profile residual'' \rwp\ (Methods). This residual misfit limits what the data can decide: The approach cannot reliably decide between two different models (or parameter sets) if their simulated \dgs\ differ by less than the residual misfit~\cite{ernst-2002}. For the same reason, a low \rwp\ does not~-- by itself~-- imply that the parameters are correct, since a (wrong) setting of a parameter can compensate for an feature that the model lacks~\cite{toby-2024}. An extreme example illustrating this point would be a diffraction experiment carried out with a primary beam dose of exactly 0. The resulting \dg\ intensity would be \(I[\bm{q}]=0\). The \dg\ of any structural model, calculated with a primary-beam dose of 0, would yield a \emph{perfect} (\rwp\ equal to 0) match with the experimental \(I[\bm{q}]=0\), but could be entirely wrong. Another problem of iterative refinement is the \emph{coupling} between model parameters. For example, the \rwp\ might be improved by shifting two unit-cell atoms into wrong directions, while finding the true structure would require to move one of them in the right direction. Because of this complication, the result of iterative structure refinement can also depend on the starting values of parameters and/or~-- if not being refined simultaneously~-- on the order in which they are refined~\cite{toby-2024}.

For large datasets, \eg\ \(10^4\) \dgs, common approach to structure determination is ``sequential'' refinement~\cite{toby-2013}: A few representative frames are refined first, sampling extra large parameter intervals or by preceding ``local'' parameter refinement with an ``evolution'' optimizer \cite{Schweinfest-2001-927}. Refinement of subsequent frames starts from the results obtained for the representative frames. Scripted ``black-box'' optimization and physics-constrained workflows automate further steps~\cite{ozaki-2020,savage-2023,chang-2025,cao-2026}. Whichever method is used, including the one presented in this work, the result has to be checked for physical plausibility. This check may rely on the experimentalist to visually inspect the refined real-space model obtained for a few frames. This is not satisfactory because the result will depend on the judgment of individual human observers. It is desirable to replace the observer-based inspection of samples by a quantitative, automated, observer-independent ``physical'' check that can be applied to the refined structure of \emph{every} frame.

Analyzing every frame is also the promise of employing ML (machine learning)  for diffractometry~-- an approach that has evolved rapidly~\cite{davel-2025}. Its applications range from the classification of crystal systems, space groups~\cite{park-2017,oviedo-2019,vecsei-2019,lee-2023,salgado-2023} to the identification of phases and crystal structures~\cite{lee-2020,szymanski-2021,lai-2025} and the quantification of phase fractions and lattice parameters~\cite{dong-2021,yue-2024-1,xrdimage-2023,yue-2024,yue-2026,mds3fl-2026}. Recent developments also include the automation of rietveld refinement itself~\cite{mun-2026}: Once trained, an ML model analyzes a \dg\ orders of magnitude faster than a refinement~\cite{dong-2021}~-- fast enough for evaluating every frame of an experiment with \eg\ \(10^4\) \dgs, possibly in real time.

Training an ML model, however, requires ``labeled'' \dgs. Outside of ML\,/\,data-science, a ``label'' suggests a category, rather than values of continuous variables. In the present context, however, ``labeled''  means \dgs\ for which we ``know'' parameters the underlying atomistic structure and microstructure, including continuous variables, such as phase mole fractions or atom coordinates. Of course, the complete atomistic structure or microstructure of macroscopic amounts of a material can only be ``known'' to a limited degree of detail, with finite error limits and limited confidence. So, what exactly ``known'' means will need precisification in each case.

In XRD, ``labels'' for real \dgs\ may be obtained by Rietveld refinement. A similar approach has been developed for quantitative evaluation of real HRTEM (high-resolution transmission electron microscopy) \emph{images}. For the latter, a quantitative correlation between reliability of atom-column coordinates and the \rwp\ has been established~\cite{Ernst-1997-469}. Either way, ``labels'' are available only for a severely limited number of \dgs\ or images, and they inherit the uncertainties of the method that produced them. \emph{Simulated} \dgs\ (or images) do not have this limitation: They can be generated in large numbers and with exact labels~\cite{mehdi-2025,cao-2025,Ernst-1997-469}. Simulated \dgs, however, differ from real ones by reduced complexity, \eg\ neglecting noise, background, instrument effects, and microstructure components \cite{Ernst-1997-469}. Consequently, ML models trained on simulated data lose accuracy on analyzing experimental data~\cite{lee-2023,zhao-2023}. So far, this accuracy could only be recovered with labeled experimental \dgs, either mixed into the training data~\cite{zhao-2023,salgado-2023} or used for fine-tuning~\cite{weiss-2016,mehdi-2026}. However, this brings back the limitation imposed by the lack of labeled real data. Broadening the training distribution can make a model more robust to the differences~\cite{tobin-2017}, but without labels, there is no way to verify on real data whether the model has ``transformed.''

Two further problems of such models are less often discussed. Firstly, a model that maps a \dg\ to parameters offers no check of whether these parameters actually reproduce the \dg. Even high accuracy against labels does not establish this: Models of similar accuracy can rely on entirely different, and sometimes physically irrelevant, features of the \dg~\cite{mehdi-2026}. Secondly, when a model trained on simulations fails on real data, there is no way to tell how much of the failure is caused by the model and how much by physics that the simulation, and possibly the reference refinement as well, does not contain.

To address such problems, one can \emph{couple} neural networks with physical models of the measurement~\cite{luo-2025,malik-2026,greco-2022}. The physical model can check every prediction of the network: It calculates the measurement from the predicted parameters, and the difference from the actual measurement shows how well the prediction fits. To learn from unlabeled data, a differentiable ``forward'' (labels \(\rightarrow\) \dg) model can be \emph{embedded} in the network, so that this difference itself serves as the training signal. This approach has been successful for modeling strain and orientation in scanning X-ray nanodiffraction~\cite{luo-2025}. Where some experimental conditions are hard to describe analytically, the network can represent them alongside the physical model, as in the refinement of three-dimensional electron diffraction data~\cite{malik-2026}. Conversely, the network can provide the physical model with starting values for an iterative refinement, as shown in X-ray and neutron reflectometry~\cite{greco-2022}. For powder X-ray \dgs, the natural physical model is the one that Rietveld refinement itself uses~-- and here we propose to couple a neural network directly with an exact, differentiable Rietveld forward model.

In AI (artificial intelligence) research, couplings of neural networks and ``physical'' models are called ``neuro-symbolic''~\cite{kautz-2022,garcez-2023}: They combine neural networks with symbolic representations of knowledge, \ie\ explicit rules, equations, or logic. We use this established term, rather than \eg\ ``physics-informed,'' because the symbolic part of our model comprises more than physical equations: It also includes an ontology. The ontology states which parameter causes which feature of a \dg\ (Methods). Every simulated forward-model run is stored in a causal knowledge graph built on this ontology~\cite{rajamohan-2025,mehdi-2026-xrdsim}, while the differentiable decoder enforces the same causal equations during training and inference. The neural and the symbolic part complement each other. A neural network learns from data and, once trained, is fast, but what it has learned is hidden in its weights. A symbolic model can be inspected term by term. Every one of its parameters has a ``physical,'' interpretable meaning. However, it needs starting values. Rietveld refinement is symbolic in exactly this sense: Its forward model is a set of physics-based equations from crystallography and diffraction theory, and its parameters are lattice parameters, phase fractions, and microstrains. The ML models discussed above, in contrast, are ``neural.'' Combined, the network does what the refinement can not, \ie\ analyze every frame without starting values, while the forward model does what the network cannot, \ie\ check whether the predicted parameters reproduce the \dg. This check, however, requires an appropriate physical model of the measurement, which limits the approach to problems for which such a model exists.

This leads to the question we address in this work: Can a \emph{neuro-symbolic} model trained \emph{only on simulated} \dgs~-- without a single labeled real frame~-- analyze real in-situ data to reach the performance level of a conventional Rietveld refinement? And can we quantify and understand where and why such a neuro-symbolic model may fall short? We measure the performance level in two ways: (1)~How well can the model's parameters reproduce the measured \dgs\ compared with the parameters of the reference refinement, evaluated in the same forward model with the same parameters held fixed? (2)~How closely do the parameters themselves agree with the reference values?

\begin{figure}
    \centering
    \includegraphics[width=0.99\linewidth]{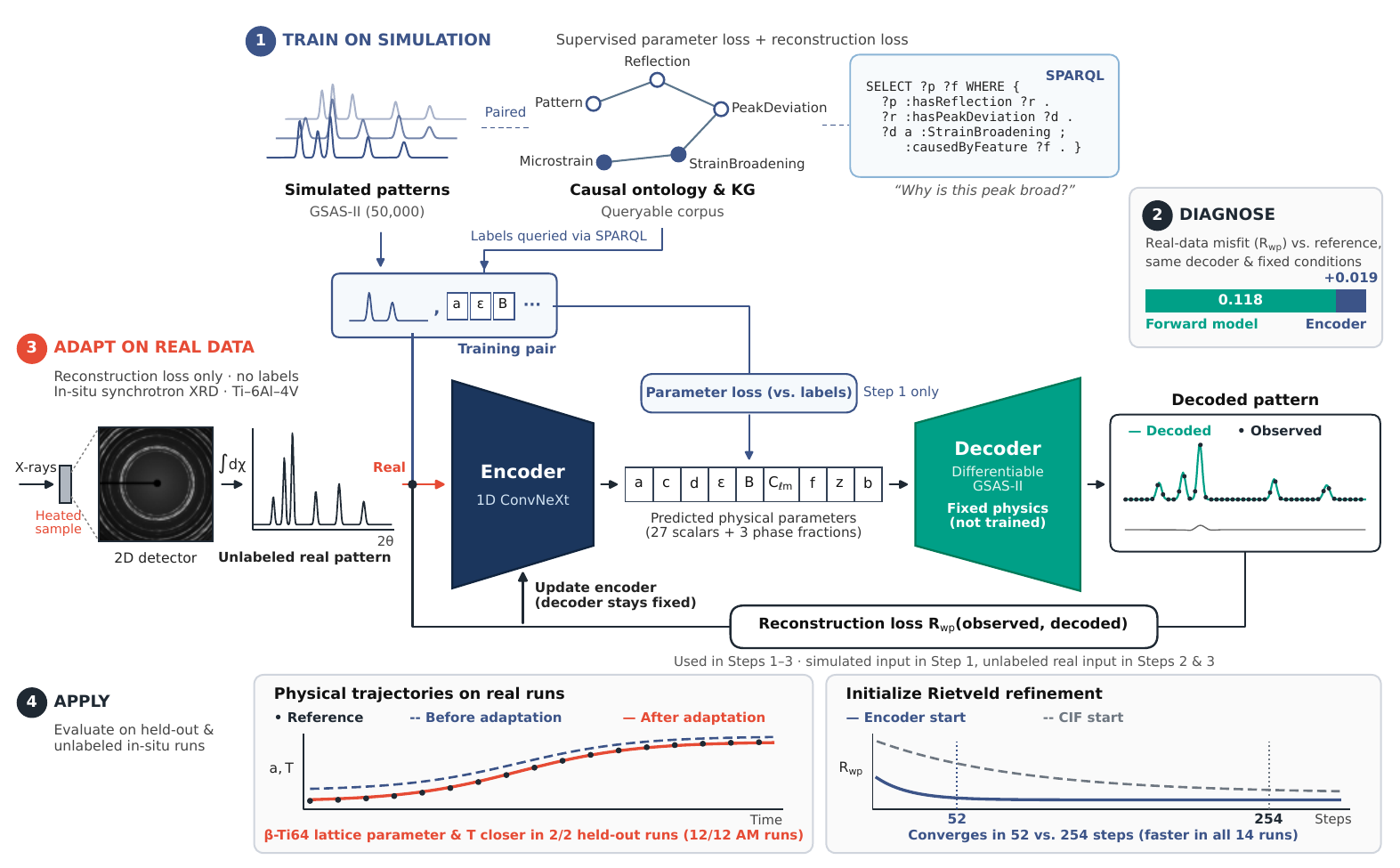}
    \caption{Overview of the proposed approach. (1)~A neural encoder is
      trained on GSAS-II \dgs, each paired with a causal knowledge graph
      from which the training labels are queried. (2)~The same symbolic
      decoder, evaluated with the parameters of the sequential Rietveld
      refinement and with those of the encoder, separates the misfit
      caused by the forward model from that caused by the predicted
      parameters. (3)~The encoder is adapted on unlabeled experimental
      \dgs\ through the reconstruction loss alone. The decoder stays
      fixed. (4)~The adapted encoder predicts the parameters of every
      frame and provides starting values for Rietveld refinement. The
      curves in (4) are illustrative.}
    \label{fig:graphical}
\end{figure}

We answer these questions with a neuro-symbolic model in which a neural encoder predicts the parameters of a \dg\ and a symbolic decoder turns these parameters back into a \dg. The decoder is a differentiable transcription of the forward model of GSAS-II~\cite{toby-2013}, a widely used open-source program for Rietveld refinement. Figure~\ref{fig:graphical} shows an overview of the approach.

\section*{Methods}\label{sec:methods}

\subsection*{The Experimental Dataset}

In \tisf\ (or Ti64), ``6'' and ``4'' refer to the \emph{mass} fractions
of Al and vanadium. However, mass fractions are quite irrelevant in
materials science and physics. The designation is also bad because it
does not indicate that the Al mass fraction might actually be as high as
\(W_{\text{Al}}=0.0675\) \cite{ASTM-2025-B265}. In \emph{mole}
fractions, much more relevant for diffraction, the mass-fraction
composition \(W_{\text{Ti}}=0.90\), \(W_{\text{Al}}=0.06\),
\(W_{\text{V}}=0.04\) corresponds to Ti\mlo{86}\,Al\mlo{10}V\mlo{\!4},
or, indicating mole fraction ranges, \(X_{\text{Ti}}=(0.83..0.87)\),
\(X_{\text{Al}}=(0.09..0.11)\),
\(X_{\text{V}}=(0.03..0.04)\). Building on earlier in-situ synchrotron heat-treatment measurements of \tisf~\cite{brown-2021}, experimental \dgs\ of \tisf\ were recorded by Whitney
\etal~\cite{lados-2025} at the FAST (Forming and Shaping) beamline of
the Cornell High-Energy Synchrotron Source (CHESS)
\cite{nygren-2020}. Their specimens contained \(W_{\text{Al}}=0.0615..0.0639\) and \(W_{\text{V}}=0.0386..0.0415\) (AM powder, as-built AM, and wrought plate \cite{lados-2025}), \ie\ \(X_{\text{Al}}=0.104..0.108\) and \(X_{\text{V}}=0.035..0.037\). Their aim was to
understand how AM (additive manufacturing) affects the microstructure
and the phase transformation of \tisf. To this end, they built specimens
by two AM processes and subjected them, together with a wrought specimen
as a baseline, to controlled heat-treatment cycles, during which \aSF\
transforms into \bSF\ on heating and back into \aSF\ on cooling. Each specimen was enclosed in a container of 316L stainless steel, which protected it from oxidation and to which the induction heating was coupled \cite{lados-2025}. The beam passed through the container as well, so that every \dg\ contains a third phase, the austenite \gSS\ of the container. During
each cycle, a monochromatic X-ray beam of energy \SI{67.42}{\keV}
(wavelength \(\lambda=18.39\,\text{pm}\)) passed through the specimen,
and a GE~41RT detector with \(2048 \times 2048\) pixels of \Q{0.2\times
  0.2}{mm\hi{2}} recorded the diffracted intensity. From the
time-resolved phase mole fractions and solute
distribution,\footnote{The \(\upalpha\) fraction that Whitney \etal\ report is a mole fraction: It agrees to within \(3\times10^{-4}\) with the mole fraction calculated from the mass fractions refined by GSAS-II and the compositions of their structure models, whereas the mass fractions differ from it by up to 0.014.} Whitney \etal\ determined the
kinetics of the transformation, which can help optimize AM processing
and provide calibration data for microstructure simulations.

Each frame was exposed for \SI{0.16}{\s}, and ten consecutive frames
were stored together in one file of the proprietary \texttt{.ge2}
format. One such file was written every few seconds, \eg\ about every
\SI{7}{\s} in run V5-1, so that a run comprises several hundred to more
than a thousand files, and the 15 runs together produce nearly \(10^5\) frames.
We extracted the frames with the Python library
FabIO~\cite{knudsen-2013}. The ten frames of each file were
dark-corrected, averaged, and normalized. Dark-correction subtracts a
dark frame, \ie\ a frame recorded for the same duration without X-ray
exposure, and thus removes the signal the detector produces without any
X-rays. Averaging reduced the number of \dgs\ to 1/10, but improved
their signal-to-noise ratio.

\begin{figure}[ht!]
    \centering
    \includegraphics[width=0.99\linewidth]{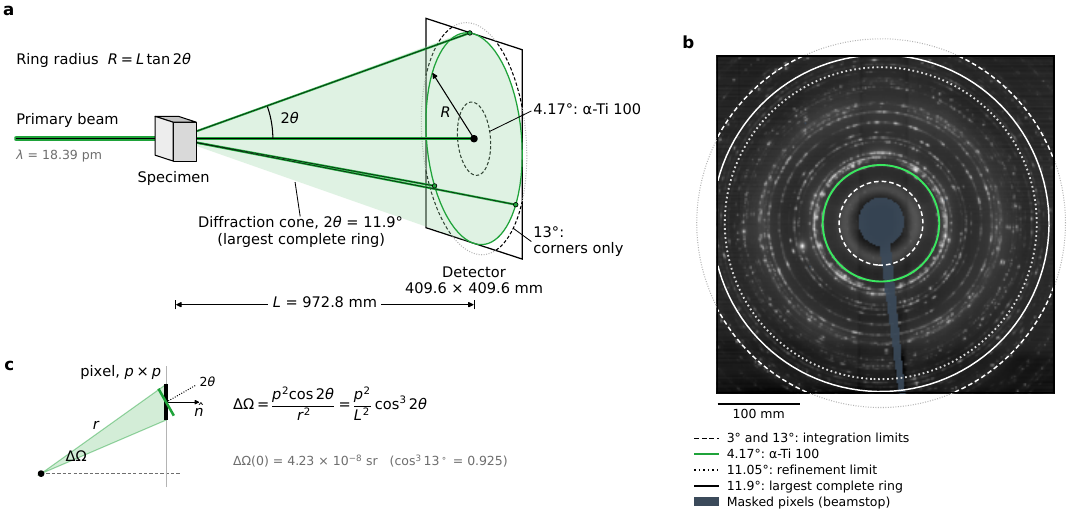}
    \caption{\textbf{Transmission geometry on the planar area detector.} (a)~Diffraction cones intersecting the planar detector, with complete rings up to \(2\theta = 11.9^\circ\) and corner-only coverage at \(13^\circ\). (b)~Recorded 2D \dg\ showing the beamstop mask and calibrated \(2\theta\) contours. (c)~Solid angle \(\Delta\Omega\) subtended at the specimen by one detector pixel.}
    \label{fig:detector-geom}
\end{figure}

We integrated the averaged data azimuthally with
pyFAI~\cite{ashiotis-2015}, using the detector geometry of the
experiment's calibration and a mask of dead and shadowed pixels. Every
\dg\ was integrated over the full ring into 2,000 bins of \(2\theta\)
between \(3^\circ\) and \(13^\circ\). Because the number of unmasked
pixels contributing to a radial bin increases with ring circumference up
to the detector edge (from about \(1\,940\) pixels per \(0.005^\circ\)
bin at \(3^\circ\) to about \(6\,890\) pixels at \(11^\circ\)) and
decreases where outer rings are clipped, the statistical weights vary
across \(2\theta\) differently from a single-counter Bragg--Brentano
scan; pyFAI propagates per-pixel Poisson counting statistics through
full pixel splitting, the pixel mask, and the intensity corrections to
yield the per-bin standard uncertainty \(\sigma_i\) used in the
experimental weights \(w_i = 1/\sigma_i^2\) of equation~\ref{eq:rwp}.
The lowest-angle Bragg reflection~-- the \(100\) reflection of \aSF,
corresponding to the largest interplanar spacing among the three
phases~-- has its intensity maximum at the scattering angle \(2\theta =
4.17^\circ\) (at room temperature), so that the \(3^\circ\) lower bound
leaves about \(1^\circ\) of pure background at smaller \(2\theta\). The
complete Debye--Scherrer ring~-- here the circular intersection, of
radius \(R = L\tan 2\theta\), of each coaxial \(2\theta\) diffraction
cone (\Fig{Ti64-XRD}) with the planar area detector, rather than the
trace on a cylindrical Debye--Scherrer camera~-- falls on the detector
up to \(11.9^\circ\) (sample--detector distance \(L = \Q{972.8}{mm}\),
half-width of the detector \Q{204.8}{mm}). Above that, part of each ring
lies beyond the edge of the detector (Fig.~\ref{fig:detector-geom}). All
comparisons with the reference refinement use \(3.0^\circ \le 2\theta
\le 11.05^\circ\), the range it refined. We kept these bins as they are,
\ie\ every \dg\ is analyzed on the grid on which it was measured,
without any resampling. The intensities were corrected for the solid
angle of each pixel (\ie\ the solid angle \(\Delta\Omega =
(A_{\text{pix}}\,\text{Cos}[\eta])/r^2 \approx
(A_{\text{pix}}/L^2)\,\text{Cos}[2\theta]^3\) that a pixel of area
\(A_{\text{pix}} = p^2\) at distance \(r = L/\text{Cos}[2\theta]\) and
ray-incidence angle \(\eta \approx 2\theta\) subtends at the diffracting
specimen; Fig.~\ref{fig:detector-geom}c) and for the polarization of the
synchrotron beam. Without these corrections, the intensity falls off
towards high angles in a way that no parameter of the powder model
describes, and a network would have to absorb it elsewhere, \eg\ in the
Debye--Waller parameters. GSAS-II's own image integration, used by
Whitney \etal, applies the same two corrections. Its powder model, which
both our simulations and our decoder use, describes transmission
(Debye--Scherrer) geometry with a polarized synchrotron beam.

\subsection*{Ontology for Simulated Data}

From the corpus of simulated \dgs, we constructed a database that is
searchable and FAIR (findable, accessible, interoperable, reusable) as
follows. To define a formal vocabulary for describing \emph{simulated}
X-ray \dgs, we created an \emph{ontology} aligned with the Materials Data Science Ontology (MDS-Onto)~\cite{rajamohan-2025} and detailed in our companion \emph{XRDSim} work~\cite{mehdi-2026-xrdsim}. It (i)~defines and
categorizes features of structure (crystal structure and
microstructure), (ii)~defines and categorizes features of X-ray \dgs,
and (iii)~specifies relationships among the features of (i) and (ii)
grounded in diffraction physics. This allows us to generate a
corresponding \emph{causal} KG (knowledge graph) for every simulated
\dg. The KG can be ingested into a database of
``subject--predicate--object'' statements called ``triple stores.'' The
resulting RDF (resource description framework) can be queried with
SPARQL (SPARQL protocol and RDF query language~-- a recursive acronym).
SPARQL is to RDF graphs what SQL is to relational databases. Thus, the
ontology constitutes the ``symbolic'' knowledge of our neuro-symbolic
model in explicit form: It states what is known about the relationship
between \dgs\ and structure. The decoder implements the same relationships as equations, and it is fixed before the encoder is trained: Every causal link of the ontology, \eg\ from microstrain to peak width, corresponds to a term of the decoder.

\subsection*{Simulated Corpus}

We simulated the \dgs\ with the scripting interface of GSAS-II \cite{toby-2013}. Each \dg\ contains all three phases -- \aSF, \bSF, and \gSS\ of the specimen container. (This differs from our approach in previous work \cite{mehdi-2025}, where we superimposed \dgs\ of individual phases.) Accordingly, the relative intensities of Bragg reflections follow consistently from the structure factors and phase mole fraction factors. For all three phases, we used the structure models of the reference refinement \cite{lados-2025}, so that the simulations, the decoder, and the reference describe the phases identically. In these models, the site occupancies of \aSF\ equal the nominal \emph{mass} fractions (\(W_{\text{Ti}}= 0.90, W_{\text{Al}}= 0.06, W_{\text{V}}= 0.04\)) rather than the corresponding mole fractions (\(X_{\text{Ti}}= 0.86, X_{\text{Al}}= 0.10, X_{\text{V}}= 0.04\)), \bSF\ has the composition Ti\mlo{0.25}Al\mlo{0.25}V\mlo{0.5}, and the container is represented by Fe on the sites of a face-centered cubic lattice. These compositions mainly change the scattering power per atom of each phase, which the phase scale factor absorbs; they do, however, enter the conversion of scale factors into mass or mole fractions. GSAS-II calculates every \dg\ directly on the \(2\theta\) grid of the experimental data, \ie\ at the centers of the 2,000 bins of \(0.005^\circ\) between \(3^\circ\) and \(13^\circ\) into which the detector images are integrated. Simulation, experiment, and decoder thus share one grid, and no \dg\ is ever interpolated.

Unlike the parameters of the specimen, those of the instrument are not sampled: They are fixed at the values of a calibration measurement. We integrated the \dg\ of the CeO\lo{2} standard (NIST SRM 674b), recorded at the beamline, exactly like the \tisf\ \dgs, and obtained the instrument profile from a Le~Bail fit. In every simulated \dg, we used this same profile, wavelength (\(\lambda = \Q{18.39}{pm}\)), axial-divergence asymmetry~\cite{finger-1994}, and polarization. The calibration is our own, on our \(2\theta\) axis. The reference refinement used its own calibration, which we use only for comparison (Results). Of the instrument parameters, only the zero shift varies, within \(\pm 0.02^\circ\). A displacement of the specimen along the primary-beam direction is not sampled, since varying the camera length \(L\) (\Fig{Ti64-XRD}) only scales the \dg~-- uniformly.

We drew the parameters of each \dg\ from a label-free prior
(Supplementary Table~1), independent of any refined specimen parameters.
Each parameter or parameter range derives from physics, literature,
instrument calibration, the experimental plan, or empirical background
shapes of experimental \dgs.
We sampled \(N_\text{s} = 50\,000\) parameter sets by LHS (Latin
hypercube sampling) \cite{mckay-1979}; simulating each \dg\ together with
its causal KG takes about \SI{0.14}{\s} on one CPU process
(\SI{7.2}{\kilo\second} on a single Intel Xeon Silver~4316 \SI{2.30}{\giga\hertz} CPU core, or a few hundred seconds
across 40 parallel cores).

For \Q{70}{\%} of the parameter sets, one specimen temperature \(T\) couples all parameters that physically depend on it. These parameters are then calculated for the selected specimen temperature. This mimics the heat treatment of the experiment in a simple way, so that a large part of the corpus lies close to the states the experiment passes through. The lattice parameters of all phases follow from linear thermal expansion,
\begin{equation}
  a[T] = a_0 \bigl(1 + \alpha_\text{L}\, (T - T_0)\bigr),
  \label{eq:cte}
\end{equation}
with coefficient of thermal expansion \(\alpha_\text{L}\) and \(T_0 =
\Q{293}{K}\). For the container, \gSS, and for \aSF, this is sufficient: The container does
not transform, and \aSF\ contains only \(X_{\text{V}}=0.01\)
(\Q{1}{at\%} = \aQ{1}{ms\%}) vanadium throughout \cite{elmer-2005}. For
\bSF, however, the lattice parameter also depends on its vanadium level,
which in turn depends on how much \bSF\ is present. Vanadium stabilizes
\bSF\ and partitions preferentially into it. At room temperature, the
little \bSF\ present is therefore enriched in vanadium, up to
\(W_\text{V}^* = 0.16\) (\Q{16}{ms\%} \aQ{16}{at\%}) \cite{elmer-2005}.
As the \bSF\ fraction grows during heating, the same vanadium is diluted
over more \bSF. Since vanadium atoms are smaller than titanium atoms,
this dilution expands the \bSF\ lattice -- by an amount comparable to
thermal expansion over the entire temperature range. Whitney \etal\ use
exactly this dependence to determine the vanadium level in \bSF\ from
the lattice parameter \cite{lados-2025}. A lattice parameter taken from a
CIF and expanded thermally would miss this effect. We therefore model it
in three steps:

First, the fraction of \bSF\ in \tisf\ follows from the \(\upalpha\rightarrow \upbeta\) transformation as
\begin{equation}
  f_\upbeta[T] = f_0 + \frac{1 - f_0}{1 + \Exp\bigl[-\frac{T - T_{1/2}}{\Delta T} \bigr]},
  \label{eq:transformation}
\end{equation}
where \(f_0\) is the \bSF\ fraction retained at room temperature, \(T_{1/2}\) the midpoint temperature at which \nicefrac{1}{2} of the remaining transformation is completed, and \(\Delta T > 0\) the temperature scale parameter governing the width of the transition. Second, vanadium partitions between the two phases according to the lever rule,
\begin{equation}
  W_\text{V}^\upbeta = \frac{W_\text{V} - (1 - f_\upbeta)\, W_\text{V}^\upalpha}{f_\upbeta},
  \label{eq:lever}
\end{equation}
where \(W_\text{V}\), \(W_\text{V}^\upalpha\), and \(W_\text{V}^\upbeta\) denote the vanadium mass fractions of the alloy, \aSF, and \bSF. Since (\ref{eq:lever}) diverges for \(f_\upbeta \to 0\), we limit \(W_\text{V}^\upbeta\) to the physical range \(W_\text{V} \le W_\text{V}^\upbeta \le W_\text{V}^*\). Third, the room-temperature lattice parameter of \bSF\ follows from linear (Vegard-type) interpolation between pure \bTi\ (\(a_0\)) and vanadium-rich \bSF\ (\(a_\upbeta^*\), at \(W_\text{V}^*\)):
\begin{equation}
  a_\upbeta^0 = a_0 + (a_\upbeta^* - a_0)\,\frac{W_\text{V}^\upbeta}{ W_\text{V}^*}\,.
  \label{eq:vegard}
\end{equation}
\Equation{cte} then expands this value to \(T\).

Finally, thermal vibrations increase with temperature and attenuate the Bragg-reflection intensities by the Debye--Waller factor. We obtain \(U_\text{iso}\) from the Debye model of thermal vibrations~\cite{warren-1990}, including zero-point motion, with the Debye temperatures of Ti and Fe~\cite{kittel-2005},
plus a static contribution from defects and solute atoms.

The first 2/3 of the parameter sets, described so far, are ``coupled'': In each of them, one specimen temperature \(T\) determines every parameter that depends on temperature. The remaining 1/3, the ``independent'' sets, cover states that this coupling excludes, \eg\ phase fractions far from equilibrium during fast heating or cooling, retained \bSF, or a container that is not at the specimen temperature. In these sets, no common temperature exists: We drew each temperature-dependent parameter independently, uniformly within the full range it spans in the coupled sets between \Q{293}{K} and \Q{1423}{K}.

In both branches, the microstructure, the texture, the zero shift, and the background are drawn independently of \(T\), and the phase scale fractions are normalized to sum to exactly 1. Each phase has an isotropic Gaussian microstrain and an isotropic Lorentzian crystallite size. The sizes range from \Q{0.03}{$\upmu$m}, where size broadening dominates the peak width, to \Q{3}{$\upmu$m}, where it is small compared with the instrument broadening. The CeO\(_2\) calibration showed that the instrument is sharp enough to resolve shape-function-related broadening in this range, so we can no longer fix the crystallite size as in our previous work. We model the texture with GSAS-II's cylindrical spherical harmonics, the texture model of the reference refinement \cite{lados-2025}: order 8 for \gSS\ (coefficients \(C_{41}\), \(C_{61}\), \(C_{81}\)) and order 4 for \aSF\ (\(C_{20}\), \(C_{40}\)) and \bSF\ (\(C_{41}\)). Not every set of coefficients is ``physical''~-- an arbitrary set can describe a negative density of crystallites in some directions. We therefore draw each coefficient uniformly within the limits at which it alone keeps the pole density positive, and scale a draw toward zero where necessary, so that the pole density is at least \Q{5}{\%} of random in every crystal and sample direction. The background is GSAS-II's Chebyshev polynomial with 7 coefficients, sampled as its level relative to the peak scale and the ratios of the higher coefficients to the first. Every \dg\ is normalized to its maximum intensity. Noise is not part of the corpus. It was added during training.

Every simulated \dg\ comes with its causal KG~\cite{mehdi-2026-xrdsim}. Besides the sampled parameters~-- including \(T\), the branch, and the texture coefficients~-- it records for every reflection the values GSAS-II used: position, structure factor, Debye--Waller, texture, Lorentz-, and polarization factors, and the size, strain, instrument, and asymmetry contributions to the peak width, each linked to the parameter that causes it. The KG thus records every parameter of the simulation, \ie\ the set of parameters is complete: From these parameters alone, the decoder recalculates the simulated \dg\ to within about \(10^{-5}\) of its maximum intensity.

\subsection*{The Model Architecture}

\begin{figure*}
    \centering
    \includegraphics[width=1\linewidth]{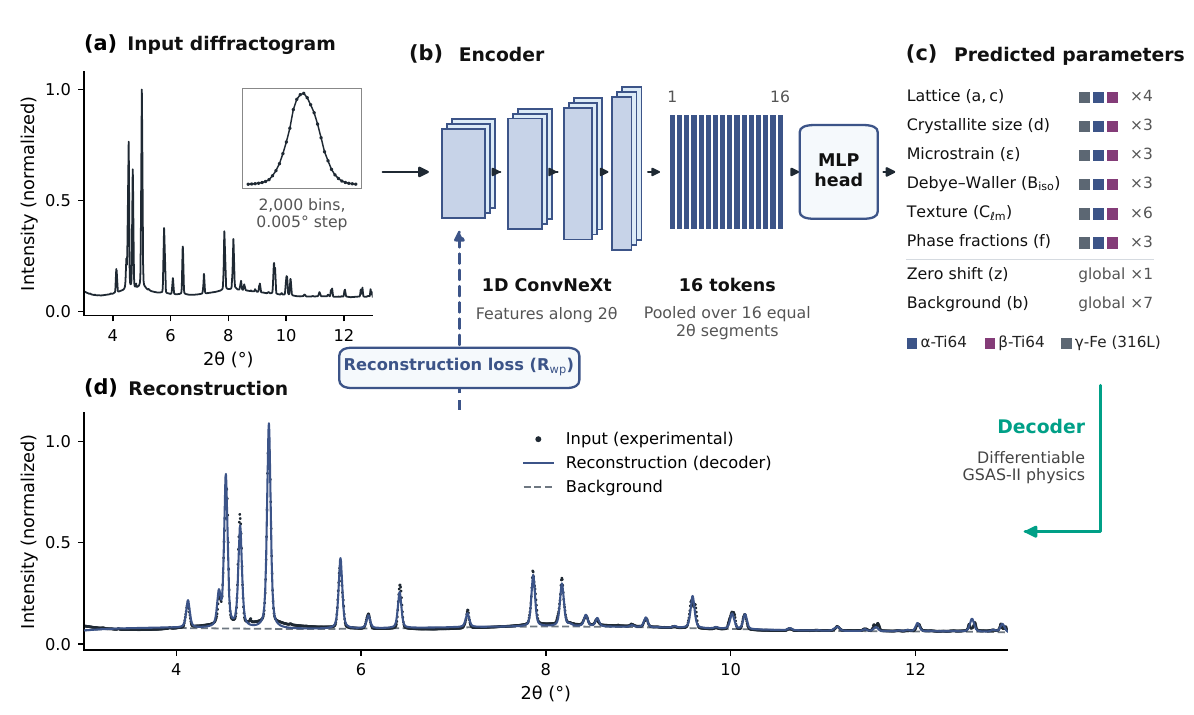}
    \caption{Encoder--decoder model. (a) Experimental diffractogram on the 2,000 bins of the integration. (b) The 1D ConvNeXt encoder. Its final features are averaged over 16 equal segments of the \(2\theta\) range, so each token keeps the part of the diffractogram it comes from. (c) The 27 parameters and 3 phase fractions predicted by the MLP head. (d) The decoder, a differentiable transcription of GSAS-II's profile model, turns them back into a diffractogram. The reconstruction loss between (d) and (a) is back-propagated through the decoder into the encoder.}
    \label{fig:arch}
\end{figure*}

The model consists of an encoder and a decoder (Fig.~\ref{fig:arch}). The encoder is neural: It learns from the simulated \dgs\ how to map a \dg\ to its parameters. The decoder is symbolic: It contains nothing learned, only the equations of the forward model, so that every term can be traced to a physical cause. The encoder is a 1D version of ConvNeXt~\cite{liu-2022}, a convolutional network. Convolutions suit \dgs\ well: The peaks are local features, but the parameters we are after are not -- a lattice parameter, for example, is encoded in the positions of all reflections of a phase across the whole \(2\theta\) range. ConvNeXt combines large convolution kernels with successive downsampling, so that its final features see the entire \dg. A standard ConvNeXt then averages these features over the whole input before the output layers. For classifying images, this is intended, since it does not matter where in the image an object lies. For a \dg, however, the position of a feature \textit{is} the information. In order to preserve positional information from the patterns, we therefore average the final features only within 16 segments of the \(2\theta\) range and pass all of them to the output layers, so that every feature keeps the part of the \dg\ it comes from. The input of the encoder is the \dg\ alone, i.\,e. its intensity on the 2,000 bins of the integration, normalized to its maximum. Wavelength and instrument profile are known from the calibration and are not inputs. From the \dg, the encoder predicts two sets of outputs. The first comprises 27 parameters: the lattice parameters, crystallite size, microstrain, and Debye--Waller parameter of each phase, the six spherical-harmonic texture coefficients, the zero shift, and the seven background coefficients (used only in training~-- see below). The second comprises the three phase fractions, which pass through a softmax, so that they are positive and sum to exactly 1 by construction.

The decoder turns these parameters back into a \dg. It is a transcription of the equations GSAS-II uses to calculate a powder \dg\ -- the same equations that generated the training data (Table~\ref{tab:decoder}). From the lattice parameters and the zero shift, it calculates the positions of all reflections. It also contains GSAS-II's correction for a displaced specimen, which the encoder does not predict. The intensities follow from the structure factor, which includes the anomalous scattering of each element and the Debye--Waller factor, and from the multiplicity, the Lorentz and polarization factors, and the spherical-harmonic texture factor. The widths follow from the instrument, the crystallite size, and the microstrain. Each reflection is then drawn as a pseudo-Voigt peak with the axial-divergence asymmetry of Finger \etal~\cite{finger-1994}, and the Chebyshev background is added. Wherever GSAS-II follows a convention of its own, \eg\ which reflections it includes near the ends of the \dg\ or how far from its center it evaluates each peak, the decoder follows it as well. On the same parameters, both produce the same \dg. The decoder is written in PyTorch, so that it is differentiable with regard to its parameters. The gradient of any difference between the calculated and the observed \dg\ flows back through the physics into the encoder. The ontology decides which parameter enters which term, \eg\ the microstrain only the peak width and the Debye--Waller parameter only the intensities. The decoder does not model absorption or extinction, and neither did the simulations.

Scale and background are treated differently from the physical parameters. The calculated \dg\ is
\begin{equation}
  y^\text{calc}_i = s\left[p_i(\boldsymbol\theta) + b_i\right],
  \label{eq:ycalc}
\end{equation}
where \(p_i(\boldsymbol\theta)\) are the peaks the decoder computes from the physical parameters \(\boldsymbol\theta\) and \(b_i\) is the 7-term Chebyshev background. During synthetic training, \(b_i\) is the encoder's prediction, and only the overall scale \(s\) is solved by least squares, since every simulated \dg\ is normalized to its maximum. Everywhere else -- on the synthetic test set, during label-free adaptation, and on every experimental \dg\ -- the encoder's background predictions are not used. Since scale and background both enter linearly, we solve for \(s\) and the seven background coefficients for every \dg\ together in closed form by weighted least squares, as a Rietveld refinement does for the same parameters. All physical parameters come from the encoder. We report
\begin{equation}
  R_{\text{wp}} = \sqrt{\frac{\sum_i w_i \left(y_i - y^{\text{calc}}_i\right)^2}{\sum_i w_i\, y_i^2}}.
  \label{eq:rwp}
\end{equation}
On simulated \dgs, \(w_i\) are the inverse noise variances of each \dg. On experimental \dgs, \(w_i = 1/\sigma_i^2\) from the integration, evaluated over \(3.0^\circ \le 2\theta \le 11.05^\circ\), the range of the reference refinement (Supplementary Table~2 compares closed-form background solving with using the encoder's own background prediction).

\subsection*{Training}
We split the \(50\,000\) simulated \dgs\ into training, validation, and test sets (\Q{80}{\%}, \Q{10}{\%}, \Q{10}{\%}). The neuro-symbolic model was trained on Nvidia V100 and L40S GPUs with a batch size of 256. Because each \dg\ is a 1D vector of 2,000 points, a single verified forward pass requires \Q{10.6}{GFLOP} (\(1.06\times10^{10}\) floating-point operations, counting one multiply--accumulate as two FLOPs): \Q{10.55}{GFLOP} in the 54.4-million-parameter ConvNeXt encoder and only \Q{7.4}{MFLOP} (\Q{0.07}{\%}) in the symbolic decoder and closed-form weighted least-squares background solve. Full 483-epoch pretraining required \Q{642}{PFLOP} (\Q{1.33}{PFLOP} per epoch) and completed in \SI{71}{\kilo\second} (\SI{105}{\s} per epoch on an L40S GPU, with the non-matrix crystallographic operations of the differentiable decoder adding less than a quarter to each epoch's runtime), and once trained, evaluating both the encoder and the symbolic decoder takes about \SI{1.4}{\milli\second} per \dg\ (\Q{82.4}{TFLOP}, under \SI{16}{\s}, for all 7\,794 experimental \dgs\ on one L40S or V100 GPU).

To prepare the encoder for experimental data, we added noise to every training \dg, with a fresh draw in every epoch. In the workflow we propose, the corpus is simulated before the experiment, so the noise cannot be taken from the experimental \dgs. Instead, we drew it from ranges that follow from the detector and the integration. Counting statistics produce Poisson noise, whose level depends on how many counts a bin of the integrated \dg\ collects. A bin sums several hundred to a few thousand pixels, and each pixel holds anything from a few counts to the limit of the detector, so we drew the counts at the maximum of the \dg\ log-uniformly over three orders of magnitude. A Gaussian term accounts for the readout noise of the detector. Finally, the noise of neighboring bins is not independent. The integration splits every pixel over about two bins, and the point-spread function of the detector couples neighboring pixels. We therefore correlated the noise along \(2\theta\), with a correlation length drawn for every \dg\ between zero (uncorrelated) and a few bins. Only afterwards did we compare these ranges with the experimental \dgs. The difference of two consecutive frames of a run contains only their noise, since both frames share every real feature of the \dg. The counts, the Gaussian noise, and the correlation length of the experimental \dgs\ all lie within the ranges of the training noise. The validation and test \dgs\ carry noise from the same distribution, but a fixed draw, so that their losses are comparable from epoch to epoch.

The ``loss'' has two parts. The ``parameter loss'' compares the predicted with the true parameters -- a Huber loss \cite{huber-1964} on the 27 parameters, each standardized to zero mean and unit variance (microstrain, crystallite size, and background level on a logarithmic scale), and a squared error on the phase fractions. The ``reconstruction loss'' compares the \dg\ built by the decoder with the input \dg. Like \(R_\text{wp}\) in a Rietveld fit, it weights every data point with the inverse of its noise variance, \(w_i = 1/(y_i/C + \sigma^2)\), where \(C\) and \(\sigma\) are the Poisson and Gaussian levels of the noise that was drawn for this \dg. The total loss is the sum of both, with the reconstruction loss weighted by 0.5. During the first 15 epochs, the encoder's predictions are still far off, and the decoder would turn them into \dgs\ that carry no useful gradient. We therefore trained on the parameter loss alone at first and phased the reconstruction loss in over the following 15 epochs.

The parameters were optimized with AdamW \cite{loshchilov-2019} at a learning rate of \(5 \times10^{-5}\), increased linearly over the first 5 epochs and then decreased along a cosine to 0. To prevent overfitting, we implemented \emph{early stopping} \cite{prechelt-1998} on the validation parameter loss with a patience of \(15\) epochs, which terminates training when the validation parameter loss fails to improve for \(15\) consecutive epochs. Training was allowed to run for at most \(500\) epochs. We kept the checkpoint with the lowest validation parameter loss. To test the effect of the decoder, we also trained the same encoder with the parameter loss alone.

\section*{Results}\label{sec:results}

\subsection*{Forward Model Validation}\label{sec:dec-val}
Before training the model, we tested whether the decoder reproduces the
output of GSAS-II: If the decoder is an exact transcription of the
forward model of GSAS-II, it must calculate from the same parameters
exactly what GSAS-II calculated from them. We therefore passed the
refined parameter values of the reference runs through the decoder and
compared the result with those of GSAS-II, reflection by reflection
(Table~\ref{tab:decoder}). The underlying data includes the results of
8\,537 converged refinements from 14 runs. For each refinement, the
decoder was evaluated with the refined lattice parameters, phase scales
and microstrains, the values the refinement held fixed, and the
refinement's instrument parameters, and compared with the reflection
list GSAS-II stored for the same refinement (187\,800 reflections of
phases above 1~wt\%). Values are relative deviations \(|\textsf{Decoder}
- \text{GSAS-II}|/\text{GSAS-II}\), except for the peak position
(degrees) and the texture factor (absolute). Texture factors:
spherical-harmonic coefficients refitted to the stored $P_\mathrm{o}$,
which GSAS-II stores in single precision. Intensity factors: deviation
of $I_\mathrm{corr}^\text{GSAS-II}/I_\mathrm{corr}^\text{decoder}$ from
its median over all reflections of a refinement (the unstored histogram
scale), with the stored $P_\mathrm{o}$ in both. For every quantity, the
decoder output agrees with the GSAS-II output to within the numerical
precision in which GSAS-II stores it.

\begin{table}[ht!]
  \centering
  \caption{\textbf{Comparison Between Decoder and GSAS-II Output}}
\label{tab:decoder}
\begin{tabular}{lcc}
\toprule
 & Median & Maximum \\
\midrule
$d$-spacing & $0$ & $8.4\times10^{-16}$ \\
Peak position $2\theta$ (deg, absolute) & $7.9\times10^{-14}$ & $9.1\times10^{-14}$ \\
Gaussian variance $\sigma^2$ & $1.3\times10^{-14}$ & $4.3\times10^{-14}$ \\
Lorentzian FWHM $\gamma$ & $4.2\times10^{-16}$ & $8.4\times10^{-16}$ \\
Texture factor $P_\mathrm{o}$ (absolute) & $2.2\times10^{-8}$ & $4.0\times10^{-6}$ \\
Intensity factors $m\,L\,P\,V^*$ & $3.3\times10^{-15}$ & $8.4\times10^{-14}$ \\
\bottomrule
\end{tabular}
\end{table}

\subsection*{Performance on Synthetic Test Data}
Before testing the model on experimental \dgs, we evaluated it on the held-out synthetic test set. These \dgs\ come from the same distribution as the training data, so they show how well the model performs before it has to bridge the difference between simulation and experiment. Supplementary Figure~1a compares the \rwp\ at the encoder's predictions with the \rwp\ at the true parameters. At the true parameters, the median \rwp\ is a few thousandths. This is the noise floor, since only the noise of the \dg\ remains. At the encoder's predictions, the median \rwp\ is about 0.02, somewhat above the noise floor, and the two distributions lie close together. Supplementary Figure~1b shows both reconstructions for a typical test \dg. The positions and shapes of all reflections agree closely, and only minor intensity differences remain. The encoder thus learns the physical parameters that produced the simulated \dgs, and the decoder accurately reproduces these \dgs\ from them.

\subsection*{Performance on \textit{Real} Data}\label{sec:perf-real}
We now apply the model trained on simulated \dgs\ to the experimental \dgs. The encoder predicts the parameters of every experimental \dg, and the decoder calculates a \dg\ from them. As the reference, we use the sequential Rietveld refinement of Whitney \etal~\cite{lados-2025}, performed with GSAS-II~\cite{toby-2013}, in which the phase fractions, lattice parameters, microstrains, and texture coefficients of all three phases (\aSF, \bSF, and \gSS{}) were refined. For a fair comparison, we evaluate the reference values and the encoder's predictions under the same conditions, \ie\ those of this refinement: with its instrument profile, with the parameters it held fixed (crystallite size and \(U_\text{iso}\)) at its values, and over its \(2\theta\) range. One zero shift per \dg, fitted for the reference values and the encoder alike, absorbs the small calibration difference between the \(2\theta\) axis of the reference refinement and ours. Scale and background are solved as described in \nameref{sec:methods}. Under these conditions, only the refined parameters differ between the two. Leaving out the 104 \dgs\ for which Whitney \etal{} refined single frames instead of the ten-frame average, as well as one run with only two files, yields 7\,689 \dgs\ across 14 runs. Evaluating the simulation-trained model directly on experimental \dgs\ exposes the difference between simulation and experiment, known as the sim-to-real gap. Since the simulation, the reference refinement, and the decoder share one forward model, this gap can be decomposed into its causes.

\begin{figure}
    \centering
    \includegraphics[width=0.99\linewidth]{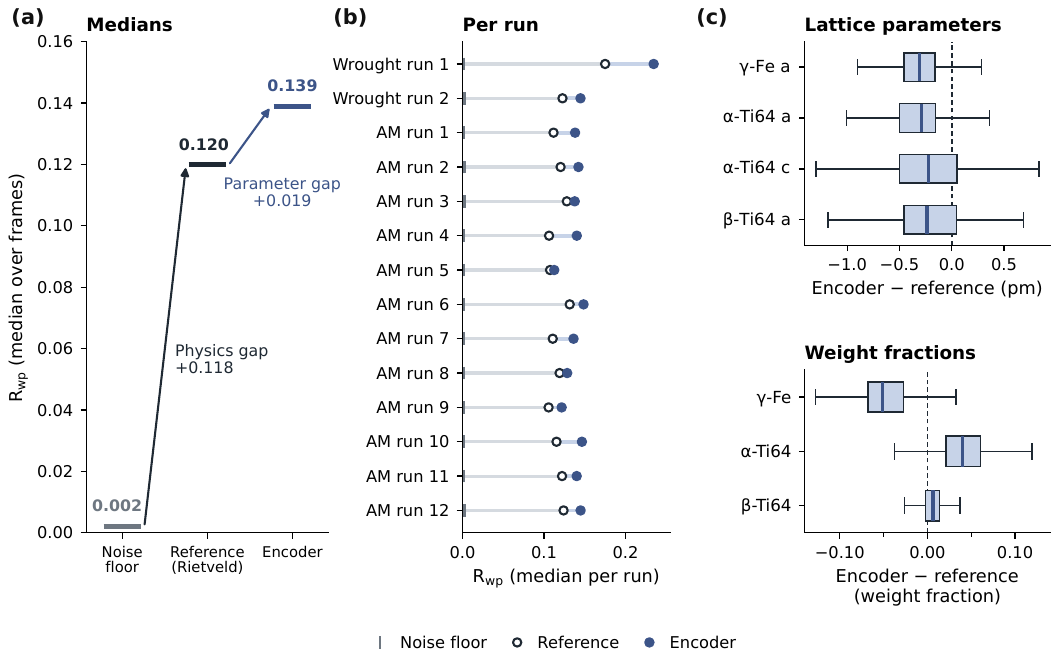}
    \caption{Decomposition of the misfit on real data into the part caused by the shared forward model (``physics gap'') and the part caused by the encoder's predictions (parameter gap). (a) Median \rwp\ of the noise floor, the reference values, and the encoder's predictions under the same conditions. (b) Median \rwp\ per run. (c) Differences between the encoder's predictions and the reference values for the lattice parameters (in \si{\pico\meter}) and mass fractions.}
    \label{fig:decomposition}
\end{figure}

Figure~\ref{fig:decomposition}a shows this decomposition. A forward model that describes everything in the measured \dgs\ would reach the noise floor, which is close to zero. Even the reference values, however, leave a median \rwp\ of 0.120. The reference refinement is therefore not the ground truth: The forward model that GSAS-II and our decoder share, with the parameters the refinement held fixed, cannot describe everything in the measured \dgs, \eg\ absorption, extinction, or a texture beyond the spherical harmonics used. We call this residual misfit of the reference values the ``physics gap.'' No network can close this gap, since it is rooted in the forward model, not in the parameters. On top of this physics gap of 0.120, the simulation-trained encoder raises the median \rwp\ only to 0.139~-- a parameter gap of just 0.019, despite never having seen a single experimental \dg. Figure~\ref{fig:decomposition}b shows the same decomposition for every run: Across all 14 runs, the physics gap accounts for the overwhelming share of the residual, and in several runs the simulation-trained encoder already nearly matches the reference fit. A low \rwp, however, does not by itself show that the predicted parameters are correct, since a parameter can compensate for an effect that the model lacks. Figure~\ref{fig:decomposition}c therefore compares the encoder's lattice parameters and mass fractions directly with the reference values: Even before any adaptation, the lattice parameters agree to within about \(\pm\SI{1}{\pico\meter}\) and the mass fractions to within about \(\pm0.05\).

Whether embedding the symbolic decoder during training helps the encoder learn parameters that are more ``physical,'' as argued in \nameref{sec:methods}, can be tested directly. To this end, we compared the neuro-symbolic encoder with an identical encoder trained on the parameter loss alone across the experimental \dgs\ under the conditions of Fig.~\ref{fig:decomposition} (Table~\ref{tab:decoder-ablation}). Coupling the decoder during training makes the predicted parameters substantially more physical and closer to the reference refinement: Lattice-parameter errors drop by \Q{37}{\%} for \gSS\ (closer in \Q{88}{\%} of \dgs), by \Q{45}{\%} for \(c\) of \aSF\ (\Q{89}{\%}), and by \Q{25}{\%} for \bSF\ (\Q{68}{\%}), while the \aSF\ phase fraction improves in \Q{73}{\%} of \dgs. The overall \dg\ fit improves as well, lowering the median \rwp\ from 0.144 to 0.139 (better in \Q{62}{\%} of \dgs\ and in 11 of the 14 runs). Requiring the predicted parameters to reconstruct the \dg\ through the forward physics during training thus guides the network toward physically consistent solutions that parameter supervision alone does not enforce.

\begin{table}[ht!]
\centering
\caption{\textbf{Effect of the Decoder During Training}}
\label{tab:decoder-ablation}
\small
\setlength{\tabcolsep}{3pt}
\begin{tabular}{lrrrcr}
\toprule
 & With & Without & \(\Delta\) & \Q{95}{\%} CI & Better \\
\midrule
\rwp\ (median)          & 0.139 & 0.144 &          &                     &              \\
\rwp\ (mean)            & 0.144 & 0.148 & \(-0.0040\) & \(-0.0075\), \(-0.0012\) & \Q{62}{\%} \\
\addlinespace
\gSS: \(a\) (pm)         & 0.34  & 0.53  & \(-0.20\)  & \(-0.26\), \(-0.15\)   & \Q{88}{\%} \\
\aSF: \(a\) (pm)         & 0.34  & 0.36  & \(-0.02\)  & \(-0.06\), \(+0.02\)   & \Q{60}{\%} \\
\aSF: \(c\) (pm)         & 0.38  & 0.69  & \(-0.31\)  & \(-0.37\), \(-0.27\)   & \Q{89}{\%} \\
\bSF: \(a\) (pm)         & 0.34  & 0.46  & \(-0.12\)  & \(-0.17\), \(-0.07\)   & \Q{68}{\%} \\
\addlinespace
\gSS{} scale fraction    & 0.031 & 0.032 & \(-0.001\) & \(-0.002\), \(+0.001\) & \Q{62}{\%} \\
\aSF\ scale fraction    & 0.033 & 0.040 & \(-0.007\) & \(-0.011\), \(-0.002\) & \Q{73}{\%} \\
\bSF\ scale fraction    & 0.020 & 0.019 & \(+0.001\) & \(-0.003\), \(+0.006\) & \Q{58}{\%} \\
\bottomrule
\end{tabular}
\end{table}

\subsection*{Label-free Adaptation on \emph{Real} Data}
The remaining parameter gap can be closed without any reference labels. Passing the experimental \dgs\ through the encoder and the fixed decoder, we minimize the \rwp\ between the calculated and measured \dgs\ for 600 steps (AdamW, learning rate \(10^{-5}\), 64 \dgs\ per step), solving scale and background by weighted least squares at every step. On a single V100 GPU, all 600 forward--backward steps require \Q{1.22}{PFLOP} and finish in \aQ{0.5}{ks} (\SI{490}{\s}, already reaching the reference \rwp\ level within \SI{40}{\s}, or \aQ{0.10}{PFLOP}). Because the gradient flows through the fixed decoder into the shared weights of the encoder, adaptation updates the network across the dataset rather than fitting each \dg\ in isolation, and no reference parameter value ever enters the loss. During adaptation, the parameters held fixed by the reference refinement remain fixed at the same values, together with a single global calibration zero shift (\(+0.005^\circ\), the median offset between the two \(2\theta\) calibrations). Because adaptation requires no labels, in normal use one can and should adapt the encoder directly on all experimental \dgs\ of the dataset being analyzed.

\begin{figure}
    \centering
    \includegraphics[width=0.99\linewidth]{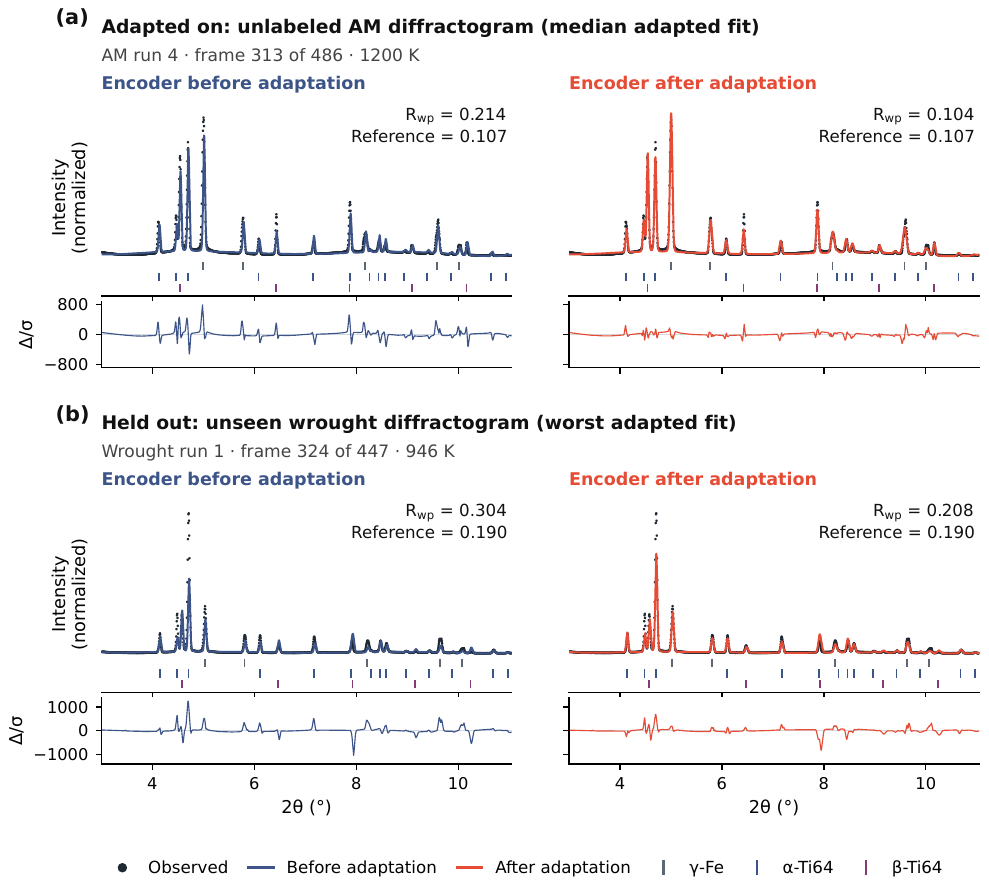}
    \caption{Label-free adaptation on real data, before (left) and after (right) adaptation. (a) Median-performing fit on unlabeled data included in adaptation (AM run 4 at \Q{1200}{K}). (b) Worst-case fit across the unseen wrought runs withheld from adaptation (at \Q{946}{K}). Adaptation reaches the \rwp\ of the reference refinement on the adapted dataset and approaches it even on the worst unseen pattern.}
    \label{fig:adapt}
\end{figure}

Here, to also test how well adaptation transfers to a completely unseen material, we adapted the encoder on the unlabeled AM runs alone (7\,065 \dgs) and held out both wrought runs (729 \dgs) entirely: No wrought \dg\ entered the adaptation, not even without its label, despite differing in both processing route and thermal history. Across the dataset, label-free adaptation lowers the median \rwp\ from 0.139 to 0.105 under the comparison protocol of \Fig{decomposition}, matching and slightly surpassing the 0.120 of the reference refinement (Supplementary Table~2). Figure~\ref{fig:adapt}a illustrates a representative \dg\ from the unlabeled AM set (AM run 4 at \Q{1200}{K}), where adaptation reduces \rwp\ from 0.214 to 0.104, matching the 0.107 of the reference refinement. Figure~\ref{fig:adapt}b shows the single worst-fitting \dg\ across the strictly unseen wrought runs (at \Q{946}{K}): Even on this held-out worst case, \rwp\ drops from 0.304 to 0.208, approaching the 0.190 of the reference values.

\begin{figure}
    \centering
    \includegraphics[width=0.99\linewidth]{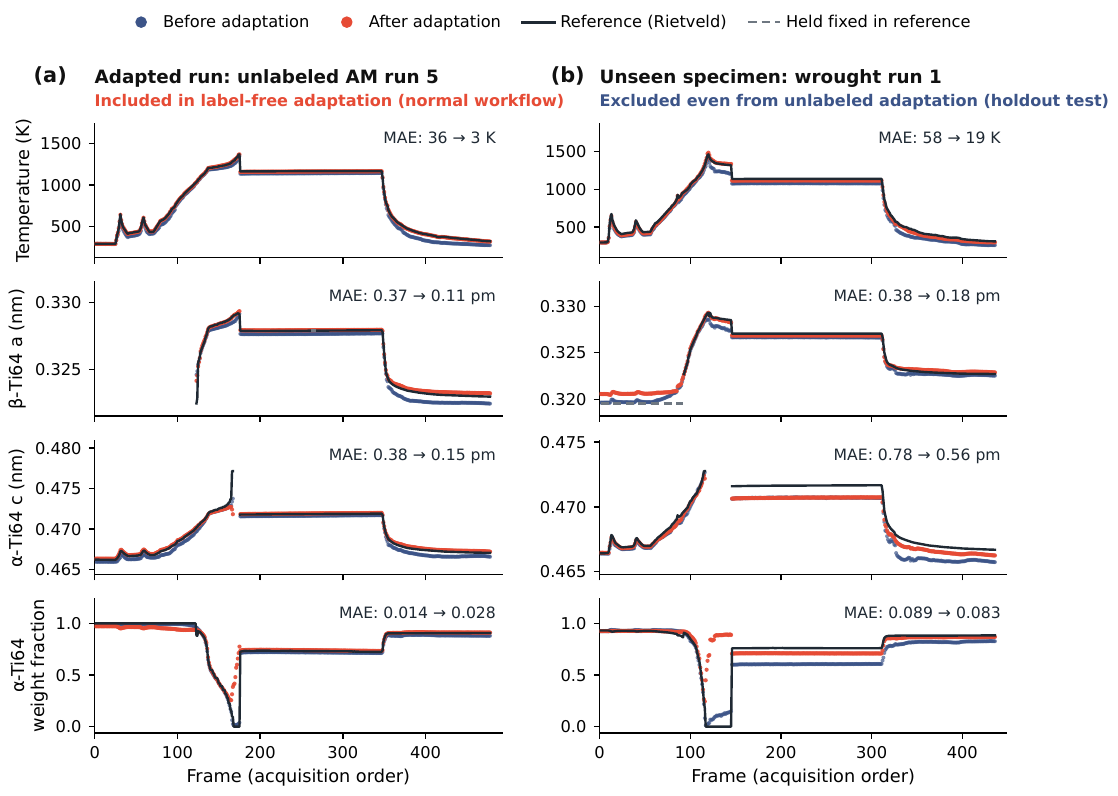}
    \caption{Physical parameter trajectories across full heat-treatment cycles before and after label-free adaptation. (a) Adapted dataset workflow (unlabeled AM run 5, included in adaptation without reference labels): Specimen temperature, lattice parameters, and \aSF\ mass fraction \(W_\upalpha/(W_\upalpha + W_\upbeta)\) all track the reference refinement closely throughout heating, isothermal hold, and cooling. (b) Unseen specimen holdout test (wrought run 1, excluded even from unlabeled adaptation): Temperature and lattice parameters still transfer strongly across processing routes, while the high-temperature \(\upalpha\)-fraction offset arises only because this unseen specimen was withheld from adaptation. Specimen temperature is derived from the lattice parameter of \gSS{} via Eq.~(2) of Whitney \etal~\cite{lados-2025}.}
    \label{fig:traj}
\end{figure}

To verify that the parameters themselves remain physical throughout a heat treatment, we followed the predicted trajectories frame by frame (Fig.~\ref{fig:traj}). Figure~\ref{fig:traj}a shows an unlabeled run included in adaptation (AM run 5), representing the intended workflow in which the model is adapted directly on the experimental dataset without labels. Across heating above the \(\upbeta\) transus, the isothermal hold, and cooling, every physical parameter tracks the reference refinement closely: Adaptation reduces the mean absolute deviation from \Q{36}{K} to \Q{3}{K} in specimen temperature, from \Q{0.37}{pm} to \Q{0.11}{pm} in \(a\) of \bSF, and from \Q{0.38}{pm} to \Q{0.15}{pm} in \(c\) of \aSF, while reproducing the \aSF\ mass fraction throughout the entire cycle (mean absolute deviation 0.028). Figure~\ref{fig:traj}b contrasts this with a strict cross-specimen holdout test on wrought run 1~-- a specimen of different processing and thermal history that was deliberately excluded even from unlabeled adaptation. Even without ever seeing a single frame of this specimen, adaptation on the AM runs transfers strongly to its specimen temperature (\Q{58}{K} to \Q{19}{K}) and lattice parameters (\Q{0.38}{pm} to \Q{0.18}{pm} for \bSF\ \(a\); \Q{0.78}{pm} to \Q{0.56}{pm} for \aSF\ \(c\)). Only on this unseen holdout, during the high-temperature excursion where \(\upalpha\) reflections vanish, does the unadapted specimen retain a residual \(\upalpha\)-fraction offset~-- a gap that disappears when the run itself is included in label-free adaptation as in Fig.~\ref{fig:traj}a. In practice, because adaptation uses no labels, every frame of a dataset can and should be included directly.

\subsection*{Resolving Sub-Second Transients and Unrefined Studies}
Sequential Rietveld refinement propagates starting parameters from frame to frame and relies on ten-frame averaging and manual re-initialization~\cite{toby-2013,lados-2025}; when rapid cooling produces weak emerging \aSF\ reflections (below \Q{5}{\%} of background intensity) or large frame-to-frame parameter shifts, sequential fits can diverge or lock to unphysical baselines, while manually supervising tens of thousands of unaveraged frames and additional exploratory runs becomes prohibitive. Consequently, in their fastest continuous-cooling experiment~-- recorded in a continuous \SI{6.25}{\hertz} (\SI{0.16}{\s} per frame) burst mode~\cite{lados-2025}~-- Whitney \etal\ omitted the initial \SI{9.4}{\s} of the quench ramp, excluded all early \aSF\ fractions below \(0.30\), left the fast-cooling transformation-start temperature undetermined on their continuous-cooling diagram, and encountered a thermal-expansion baseline artifact in the high-rate vanadium partitioning curve~\cite{lados-2025}. Likewise, an entire three-cycle \(\upbeta\)-solutionizing study recorded during the same synchrotron campaign~-- holding one LPBF \tisf\ specimen at \Q{1323}{K} for \SI{60}{\s}, \SI{300}{\s}, and \SI{1.8}{\kilo\second} on successive cycles before cooling at \SI{4.5}{K/s}~-- remained unrefined and unpublished.

Our neuro-symbolic architecture removes each of these bottlenecks. Because the encoder predicts parameters independently for every frame, no sequential seed is needed and fit errors cannot propagate across frames. Because the synthetic training noise spans \(10^5\) to \(10^8\) counts per \dg, single unaveraged \SI{0.16}{\s} frames (\aQ{1.5\times10^6}{\text{effective counts}}) lie directly within the training distribution, enabling native evaluation at the full \SI{6.25}{\hertz} detector rate without ten-frame averaging. Bounding predicted microstrains within the physical prior (\(\le 0.035\)) during label-free adaptation (\Q{1.22}{PFLOP}; \SI{0.41}{\kilo\second} on a single Nvidia Tesla~P100 GPU, using only unlabeled AM ten-frame \dgs) prevents absent \aSF\ peaks from smearing into the background, resolving the high-temperature-edge case seen on the unadapted holdout of Fig.~\ref{fig:traj}b. Finally, because phase scales and background enter the calculated profile linearly, the fixed symbolic decoder solves the three non-negative phase scales together with the Chebyshev background in closed form~-- just as a Rietveld refinement does~-- and resolves a fundamental crystallographic degeneracy above the \(\upbeta\) transus: Under the Burgers orientation relationship (alignment of close-packed planes and directions), \((0002)_\upalpha\) coincides with \((110)_\upbeta\) to within \(0.002^\circ\) in \(2\theta\), allowing an unconstrained three-phase fit to assign nonzero basal \aSF\ intensity to pure \bSF\ without penalty in \rwp. Evaluating each \dg\ with and without \aSF\ inside the fixed decoder under one universal Bayesian information criterion~\cite{schwarz-1978} (\(\Delta R_\text{wp} / R_\text{wp} > k\,\text{Ln}[N_\text{eff}] / (2 N_\text{eff}) = 0.0249\) for \(k = 6\) \aSF\ parameters across \(N_\text{eff} = 805\) independent bins) automates the phase-presence flag that sequential Rietveld toggles by hand, suppressing absent-phase noise to zero while verifying emerging \aSF\ reflections directly against every measured profile. Across all 1\,019 single-frame (\SI{0.16}{\s}) reference refinements of Whitney \etal~\cite{lados-2025}, this zero-label pipeline requires \Q{10.8}{TFLOP} (\Q{10.6}{GFLOP} per \dg, of which the three-phase linear scale solve and BIC verification in the symbolic decoder accounts for only \Q{26.2}{MFLOP}), evaluates the entire benchmark in \SI{5.1}{\s} on a single Tesla~P100 GPU, and achieves a lower median \rwp\ than single-frame Rietveld refinement (\(0.099\) versus \(0.101\) on the AM runs, with a two-phase \aSF\ fraction mean absolute deviation of \(0.011\)).  

\begin{figure}
    \centering
    \includegraphics[width=0.99\linewidth]{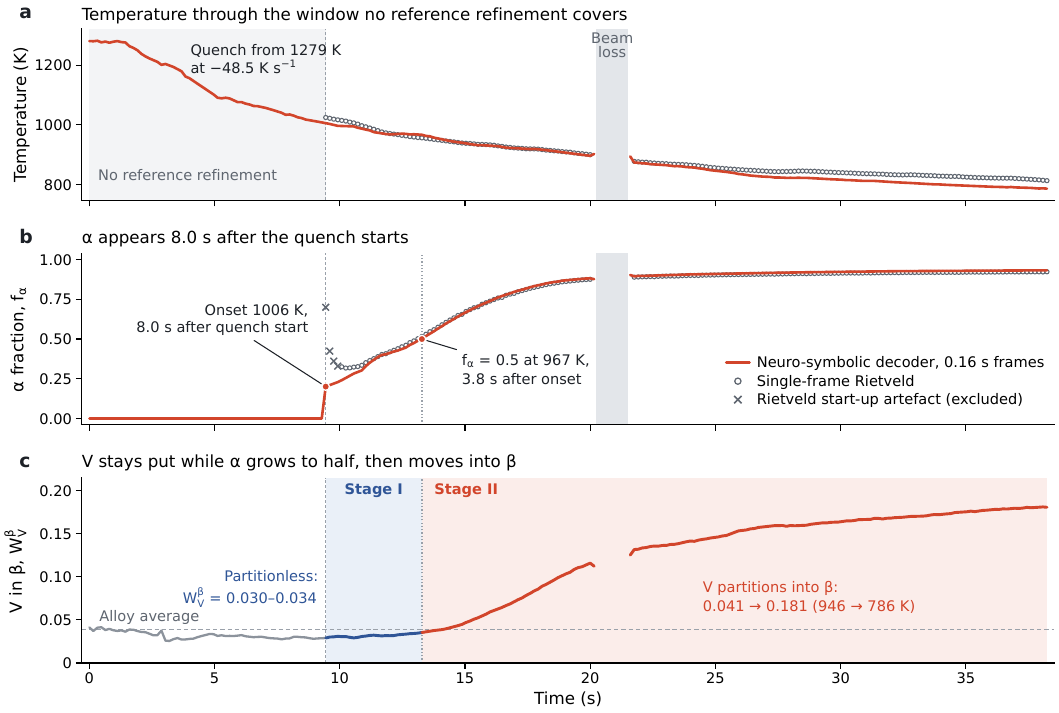}
    \caption{\textbf{Sub-second analysis of the rapid-quench burst experiment~\cite{lados-2025}.} (a)~Specimen temperature derived from the \gSS\ lattice parameter, recovering the unrefined initial quench ramp. (b)~Evolution of the \aSF\ fraction across nucleation onset and the converged reference range. (c)~Vanadium mass fraction \(W_\text{V}^\upbeta\) in \bSF, separating the initial partitionless stage from subsequent vanadium rejection.}
    \label{fig:v14}
\end{figure}

Applying this pipeline to the 240 continuous \SI{0.16}{\s} frames of the rapid-quench burst requires \Q{2.5}{TFLOP} (\SI{1.2}{\s} on a single Tesla~P100 GPU) and recovers the entire transformation trajectory (Fig.~\ref{fig:v14}). Across the previously unrefined \SI{0}{\s} to \SI{9.4}{\s} window, the specimen departs from pure \bSF\ at \Q{1279}{K} (\rwp\ of \(0.097\)) and cools at rates reaching \SI{-49}{K/s} (Fig.~\ref{fig:v14}a). Statistically verified \aSF\ reflections emerge \SI{8.0}{\s} after quench departure at \(T_\text{s} = \Q{1006}{K}\)~-- supplying the missing fast-cooling start point~\cite{lados-2025}~-- and reach an \aSF\ fraction of \(0.50\) just \SI{3.8}{\s} later at \Q{967}{K}, thereafter tracking the 166 converged single-frame reference refinements of Whitney \etal~\cite{lados-2025} to a mean absolute deviation of \(0.009\) (Fig.~\ref{fig:v14}b). Evaluating the \bSF\ vanadium mass fraction \(W_\text{V}^\upbeta\) from the predicted lattice parameters via the chemical-strain relation of Brown \etal~\cite{brown-2021} and Whitney \etal~\cite{lados-2025} reveals a two-stage kinetic pathway (Fig.~\ref{fig:v14}c): From nucleation onset (\Q{1006}{K}) through an \aSF\ fraction of \(0.50\) (\Q{967}{K}), \(W_\text{V}^\upbeta\) remains flat near the nominal alloy composition (\(0.030\text{--}0.034\)), before surging from \(0.041\) at \Q{946}{K} to \(0.181\) at \Q{786}{K}. Cooling rates of \SI{20}{K/s} to \SI{50}{K/s} place \tisf\ in the regime where partitionless massive and displacive \aSF\ formation competes with diffusional growth~\cite{ahmed-1998}, and bainitic-like displacive lath formation precedes subsequent vanadium rejection into retained \bSF~\cite{ohmori-1994,lados-2025}; the unaveraged \SI{0.16}{\s} diffraction series resolves both stages directly in situ.

\begin{figure}
    \centering
    \includegraphics[width=0.99\linewidth]{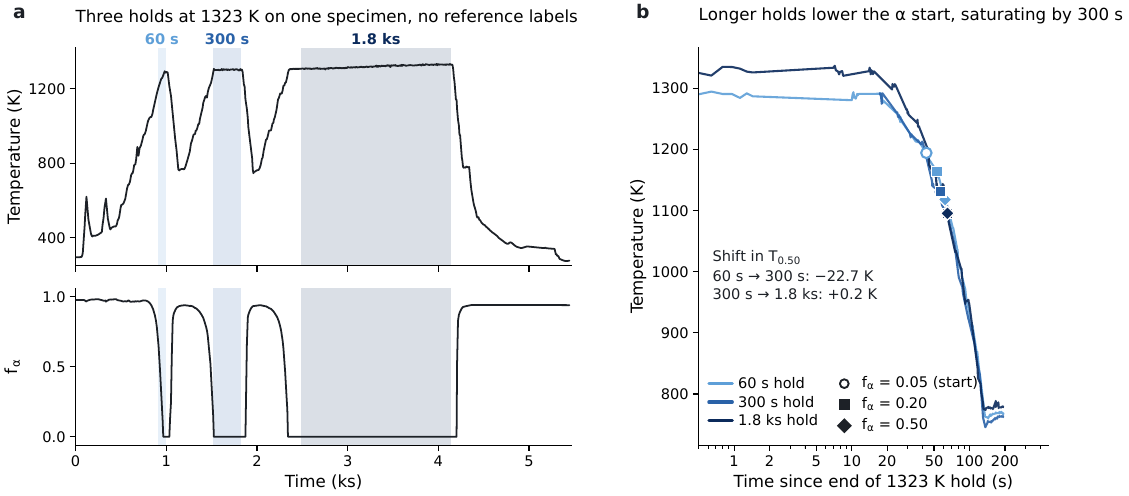}
    \caption{\textbf{Zero-label analysis of the unrefined three-cycle \(\upbeta\)-solutionizing study.} (a)~Specimen temperature and \aSF\ phase-fraction timeline across three successive \Q{1323}{K} solutionizing holds. (b)~Continuous-cooling transformation curves from unaveraged \SI{0.16}{\s} frames during the three cooling ramps, showing a downward shift after the \SI{300}{\s} hold followed by saturation.}
    \label{fig:v32}
\end{figure}

Applying the same zero-label pipeline to the unrefined three-cycle \(\upbeta\)-solutionizing experiment evaluates all 1\,510 \dgs\ (700 ten-frame sums spanning \SI{5.45}{\kilo\second} plus 810 unaveraged \SI{0.16}{\s} cooling frames) in \Q{16.0}{TFLOP} (\SI{7.5}{\s} on a single Tesla~P100 GPU), achieving a median \rwp\ of \(0.105\) across the \SI{0.16}{\s} cooling ramps without a single reference label (Fig.~\ref{fig:v32}a). Extending the \Q{1323}{K} \(\upbeta\)-hold from \SI{60}{\s} in Cycle~1 to \SI{300}{\s} in Cycle~2 shifts the subsequent \SI{4.5}{K/s} \(\upbeta \rightarrow \upalpha\) cooling curve downward by \Q{23}{K} to \Q{33}{K}, lowering the midpoint transformation temperature \(T_{0.50}\) from \Q{1118}{K} to \Q{1095}{K} (Fig.~\ref{fig:v32}b)~-- a shift independently corroborated by the beamline optical pyrometer (\Q{-29}{K} at \(f_\upalpha = 0.20\)). Extending the \Q{1323}{K} hold sixfold further to \SI{1.8}{\kilo\second} in Cycle~3, however, produces no further undercooling shift (\(T_{0.50} = \Q{1095}{K}\), within \Q{0.2}{K} of Cycle~2). Above the \(\upbeta\) transus, \tisf\ experiences rapid initial \(\upbeta\)-grain coarsening~\cite{gil-2000} that reduces the prior-\(\upbeta\) grain-boundary area per unit volume available for heterogeneous grain-boundary \(\upalpha\) nucleation and delays transformation during continuous cooling to lower temperatures~\cite{gil-2001,kherrouba-2019}, before boundary migration stagnates under crystallographic-texture and specimen-scale constraints~\cite{ivasishin-2002}. Automated neuro-symbolic evaluation of the archival raw frames reveals directly that this prior-\(\upbeta\) coarsening suppression of \(\upalpha\) nucleation saturates within \SI{300}{\s} at \Q{1323}{K}.

\subsection*{Encoder as a Rietveld Initializer}
\begin{figure}
    \centering
    \includegraphics[width=0.99\linewidth]{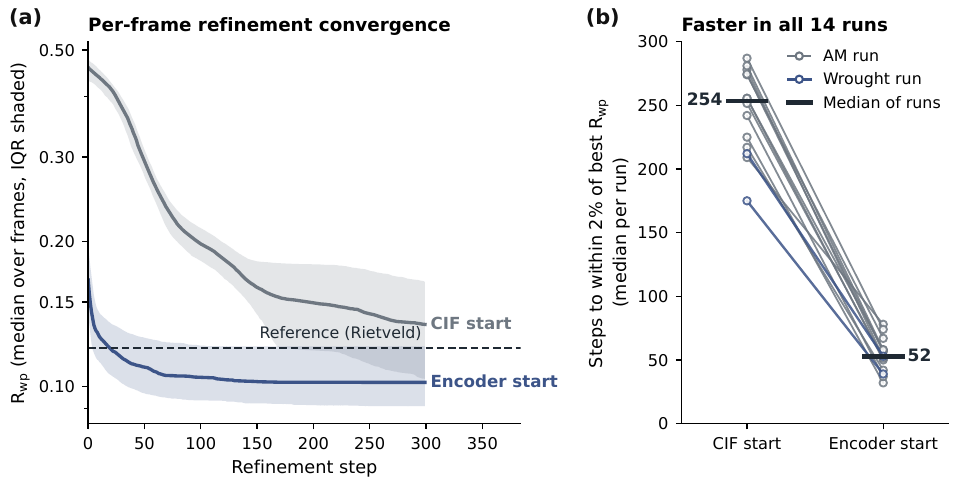}
    \caption{Evaluating the model as a Rietveld initializer across the 14 runs (776 \dgs). (a) Convergence of refinements started from the encoder's predictions and from CIF values (median \rwp\ over frames, interquartile range shaded; horizontal line: median \rwp\ of the reference values), and (b) median steps per run required to reach within \Q{2}{\%} of each refinement's best \rwp\ (52 versus 254 steps across the 14 runs).}
    \label{fig:init}
\end{figure}

Where a conventional refinement is still preferred, the encoder can provide its starting values. In a sequential refinement, as described in the \nameref{sec:intro}, a few representative frames must first be refined carefully, and every further refinement starts from the result of the previous frame. We tested the encoder on every tenth \dg\ across the 14 runs (776 \dgs) in a direct per-frame setting, where every \dg\ is refined independently for 300 steps through the decoder by gradient-based optimization (Adam) under the conditions of the reference refinement, varying the same free parameters, \ie\ lattice parameters, microstrains, texture coefficients, and phase fractions. As the hand-free baseline, we used the values of the CIFs (crystallographic information files), \ie\ literature values of the crystal structures. A refinement from CIF values takes longer to converge than one started from the previous frame of a sequence, so this comparison does not reproduce a sequential refinement; it is, however, fair in that neither starting point requires refining any \dg\ by hand first. Figure~\ref{fig:init}a compares the convergence trajectories: Started from the encoder's predictions, the median \rwp\ reaches the reference level (0.120) in 20 steps, whereas started from CIF values, it does not reach 0.120 even after 300 steps. Figure~\ref{fig:init}b measures convergence to within \Q{2}{\%} of each refinement's own best \rwp: Started from the encoder's predictions, refinement converges roughly five times faster than from CIF values across all 14 runs (median of 52 versus 254 steps). Batched on a single V100 or L40S GPU, refining all 776 test \dgs\ simultaneously through the decoder reaches the reference fit level (20 steps; \Q{8.2}{TFLOP} for encoder initialization plus \Q{0.37}{TFLOP} across the 20 decoder steps) in \SI{15}{\s} (\SI{19}{\milli\second} per \dg) and converges (52 steps; \Q{0.96}{TFLOP} in decoder steps) in under \SI{40}{\s} (\aQ{50}{ms} per \dg).

\section*{Discussion}\label{sec:discussion}

ML (machine learning) has been applied to many tasks in X-ray
diffractometry, from phase identification~\cite{lee-2020,szymanski-2021}
and parameter quantification~\cite{dong-2021} to crystal structure
determination~\cite{riesel-2024}. Especially for in-situ experiments,
which provide video sequences with large numbers of \dgs, ML provides a
leap in evaluation speed: Once trained, an ML model can analyze
\emph{every} frame of a video sequence, whereas sequential Rietveld refinement,
even when automated~\cite{toby-2013}, is limited to a fraction of all
frames. So far, however, the following challenges have limited the practical use of ML in diffractometry:
\begin{itemize}
\item The wave function underlying the intensity distribution of a
  diffractogram and the wavefunction underlying a hypothetical 2D image
  of the material are related by a Fourier transformation. The fact that
  this transformation is lossless illustrates that the information
  content of diffractograms has the same level of complexity as the
  information content of an image. Nobody would expect that a
  hypothetical 2D X-ray image showing a projection of all atom positions
  in a macroscopic volume of \eg\ \(10^{25}\) atoms can just be
  ``labeled,'' meaning that all parameters that determine the image are
  known. This would actually require knowing the identity and position
  of every single atom in the projected volume. Correspondingly, it is
  far from possible to label a \dg\ completely. The data that represents
  the ``label'' will be a vanishingly small subset~-- roughly 24 orders
  of magnitude smaller than the total amount of information that would
  be needed to predict the \dg\ perfectly.
\item In reality, the labeling of sets of experimental \dgs\ simplifies
  the true amount by many orders of magnitude. Moreover, two sets of
  labeled \dgs\ can differ in what materials parameters the labeling
  comprises and in the error limits of every single parameter in every
  single \dg.
\item Models trained exclusively on simulated \dgs\ perform poorly on
  experimental \dgs~\cite{zhao-2023}.
\item Achieving high reliability on real \dgs\ requires large training
  sets of experimental \dgs\ that are
  labeled~\cite{zhao-2023,salgado-2023,mehdi-2026}. 
\item Labeling of experimental \dgs\ is typically limited to a partial
  set of parameters.
\item Models trained on the labeled experimental data of one facility
  generalize poorly to the data of another~\cite{yue-2026,mds3fl-2026}. 
\item Obtaining labeled experimental data is particularly challenging
  for the transitional states that materials undergo during
  in-situ experiments.
    \item The difference between simulated and real \dgs\ has been observed through its effect on accuracy, but, to our knowledge, it has not been decomposed into its causes.
\end{itemize}
 
A model that maps a \dg\ to its parameters offers no way, apart from comparing with labels, to evaluate how well the predicted parameters reproduce the \dg. Even high accuracy against labels does not establish this, since models of similar accuracy can rely on entirely different, and sometimes physically irrelevant, features of the \dg~\cite{mehdi-2026}. Our approach addresses these challenges with one innovative concept: coupling the encoder with a decoder that calculates the \dg\ from the predicted parameters. Since the decoder reproduces GSAS-II to numerical precision (Table~\ref{tab:decoder}), the fit of every prediction can be measured in the same forward model that a Rietveld refinement uses. Training the encoder with this decoder also makes the predicted parameters substantially more ``physical.'' This is shown in Table~\ref{tab:decoder-ablation}: The same encoder was trained with the parameter loss and the reconstruction loss (with decoder) and with the parameter loss alone (without decoder). \rwp: evaluated under the conditions of Fig.~\ref{fig:decomposition} (7\,689 \dgs\ of 14 runs). Lattice parameters and scale fractions: mean absolute deviation from the reference values across all 7\,794 experimental \dgs\ (lattice parameters evaluated where the phase exceeds \Q{2}{wt\%}). \(\Delta\): mean paired per-\dg\ difference (with minus without decoder, \ie\ negative values favor the decoder), with its \Q{95}{\%} confidence interval from a bootstrap over runs. Last column: share of evaluated \dgs\ for which the encoder trained with the decoder is closer. Table~\ref{tab:decoder-ablation} demonstrates that when training the encoder with the decoder, lattice parameters and phase fractions agree much more closely with the reference refinement, and the overall profile fit improves as well. The reason lies in how the decoder shapes the training. Without the decoder, the encoder only learns to reproduce normalized parameter values, counting every parameter alike regardless of how strongly it affects diffraction. With the decoder, the encoder must also predict parameters that reconstruct the \dg\ itself through the forward physics, directly penalizing unphysical parameter combinations whose Bragg peak positions, widths, or intensities fail to match the pattern.

This coupling makes the model ``neuro-symbolic''~\cite{garcez-2023}: The encoder is ``neural,'' and the decoder, together with the ontology and causal knowledge graph behind it~\cite{rajamohan-2025,mehdi-2026-xrdsim}, is ``symbolic.'' The symbolic part enters the model twice. Firstly, it generates the training data: Every simulated \dg\ and its labels follow from the equations of GSAS-II and are recorded in its causal KG. Secondly, it enters the loss: The reconstruction loss is the forward model itself, so that the encoder learns not only to reproduce the labels but also to obey the physics. Both are established ways of combining neural and symbolic AI~\cite{kautz-2022}. In an ordinary autoencoder, the latent space holds whatever the network finds useful. In our model, in contrast, the latent space is fixed by the decoder: Every latent variable is a lattice parameter, a phase fraction, or another parameter of the powder model, with its physical unit. All results of this work rest on this property. The fit of every prediction can be measured because the decoder contains nothing learned. The sim-to-real gap can be decomposed because one symbolic model describes the simulation, the reference refinement, and the decoder. And the encoder can adapt to unlabeled data because the fixed decoder supplies the training signal that labels would otherwise provide. By the same token, the model inherits the physical boundaries of Rietveld refinement itself, as discussed below.

Since the simulation, the reference refinement, and the decoder all rest on the forward model of GSAS-II, the misfit on experimental data can be split into its causes. Figure~\ref{fig:decomposition}a shows this split: Most of the misfit, the ``physics gap,'' remains even with the reference values and therefore lies in the forward model. Only the smaller parameter gap is caused by the encoder. Closing the ``physics gap'' would require ``better physics'' (ultimately: all atom identities and exact positions), not better learning. A low \rwp\ alone, however, could also result from unphysical parameters that compensate for missing effects, a fit-level analogue of the silent failures of apparently accurate models~\cite{mehdi-2026}. We therefore compared the parameters themselves with the reference values (Fig.~\ref{fig:decomposition}c). For the lattice parameters and phase fractions of all three phases, the encoder's predictions remain physical and close to the reference values.
 
Since the decoder needs no labels, the encoder can be adapted directly on every experimental \dg\ of a dataset. Physics-aware networks trained by reconstruction alone have analyzed \dgs\ without labels~\cite{luo-2025}. Here, in contrast, the decoder complements the parameter loss on simulated \dgs, and label-free reconstruction adapts the pretrained encoder to the experimental domain, keeping the coupled parameters of a multiphase powder model anchored to physical values. Adapted without labels, the encoder matches the \rwp\ of the reference refinement (Fig.~\ref{fig:adapt}a) and reproduces the full time-resolved trajectories of temperature, lattice parameters, and phase fractions across the thermal cycle (Fig.~\ref{fig:traj}a). Even on a wrought specimen completely withheld from unlabeled adaptation, the adapted encoder approaches the reference fit (Fig.~\ref{fig:adapt}b) and transfers cleanly in temperature and lattice parameters, showing deviations in phase fraction only above the \(\upbeta\) transus on the unadapted holdout (Fig.~\ref{fig:traj}b)~-- a regime readily resolved in practice by including the entire unlabeled dataset in adaptation. Because corpus generation (\SI{7.2}{\kilo\second} on a single CPU core) and pretraining (\SI{71}{\kilo\second}) are completed before the experiment, adapting the model once data are recorded takes \aQ{0.5}{ks} on a single GPU, and subsequent inference with full physical verification runs in \aQ{1.4}{ms} per \dg~-- three orders of magnitude faster than the \SI{1.6}{\s} exposure of each ten-frame average~-- yielding verified physical parameters for every frame without refining a single frame by hand.

Resolving sub-second transients and unrefined archival scans succeeds here only because the neural encoder and the symbolic decoder act together. A purely neural network predicts parameters rapidly per frame, but cannot verify weak emerging reflections against the measured profile or resolve nested-model crystallographic degeneracies~-- such as the \((0002)_\upalpha \parallel (110)_\upbeta\) Burgers overlap above the \(\upbeta\) transus~-- where distinct phase mixtures produce indistinguishable intensities. Conversely, conventional sequential Rietveld refinement evaluates the physical forward model directly, but requires manual seeding, 10-frame averaging, and manual phase-flag toggling, blurring rapid transients, censoring early nucleation, and leaving multi-cycle exploratory scans unanalyzed~\cite{toby-2013,lados-2025}. Coupling an independent millisecond encoder with an exact, fixed symbolic decoder supplies what neither half possesses alone: The encoder eliminates sequential seed drift at the native \SI{0.16}{\s} (\SI{6.25}{\hertz}) detector frame rate, while the decoder enforces physical prior bounds, solves linear phase scales in closed form, and tests phase presence statistically against every profile residual~\cite{schwarz-1978}. On the same synchrotron campaign~\cite{lados-2025}, this synergy recovers sub-second partitionless-to-diffusional vanadium kinetics during rapid quenching in \SI{1.2}{\s} (Fig.~\ref{fig:v14}) and extracts prior-\(\upbeta\) grain-coarsening saturation across an unrefined three-cycle heat-treatment study in \SI{7.5}{\s} without a single reference label (Fig.~\ref{fig:v32}).
 
Where a manual or sequential refinement is preferred, the encoder provides physical starting values without refining any frame by hand first (Fig.~\ref{fig:init}). Network predictions have served as starting values for least-squares fits of reflectivity data~\cite{greco-2022}. Here, starting values from an encoder trained exclusively on simulations reach the reference fit level within 20 steps and converge in roughly 1/5 of the steps needed from CIF values across all 14 runs. Initializing each frame directly from the encoder also avoids propagating a failed fit along a sequential chain and can accelerate refinements of \dgs\ containing effects beyond the training prior.
 
The approach has natural scope boundaries that follow directly from its symbolic part: The model evaluates diffraction only through the physics encoded in Rietveld refinement. Firstly, the candidate phases and their crystal structures must be specified in advance, as in conventional Rietveld refinement. Secondly, the decoder represents only the structural and microstructural effects present in GSAS-II's forward equations. Features absent from that forward model~-- such as grain boundaries, interphase interfaces, local chemical heterogeneities, or individual defect arrangements, as well as unexpected phases or texture beyond the chosen spherical harmonics~-- cannot be accessed directly by the method and remain in the residual misfit (the ``physics gap''). Consequently, the approach succeeds only to the extent that the parameters included in the forward model dominate the measurable features of the \dg; unmodeled effects should be diagnosed by inspecting the predicted parameters alongside \rwp, just as in conventional refinement. More generally, the approach applies wherever an explicit physical forward model of the measurement exists.

\section*{Conclusion}\label{sec:conclusions}

We asked whether a neuro-symbolic model trained exclusively on simulated \dgs\ can match a reference Rietveld refinement on real in-situ synchrotron data without a single labeled experimental frame~-- and we find that it not only matches sequential refinement, but surpasses severe practical limits of that approach. Coupling the neural encoder to an exact, differentiable Rietveld decoder makes every prediction physically verifiable, separates the sim-to-real misfit into the forward-model's ``physics gap'' and the much smaller encoder parameter gap, and guides pretraining toward substantially more physical lattice parameters and phase fractions than label supervision alone~-- because requiring predicted parameters to reconstruct the \dg\ through the forward physics directly penalizes unphysical parameter combinations whose Bragg peak positions, widths, or intensities fail to match the pattern. Because the fixed decoder supplies its own label-free training signal, adapting the encoder directly on unlabeled experimental \dgs\ closes the remaining parameter gap in \aQ{0.5}{ks} on a single GPU, transfers across processing routes to unseen specimens, and subsequently delivers physically verified parameters in \aQ{1.4}{ms} per \dg~-- three orders of magnitude faster than the \SI{1.6}{\s} exposure of a ten-frame average. Crucially, because the encoder evaluates every frame independently without sequential seed drift, while the decoder enforces physical bounds and verifies emerging reflections directly against the profile residual, analysis extends natively to unaveraged \SI{0.16}{\s} (\SI{6.25}{\hertz}) detector frames and unrefined archival scans: On the same synchrotron campaign, the model resolves sub-second partitionless-to-diffusional vanadium kinetics during rapid quenching in \SI{1.2}{\s} and extracts prior-\(\upbeta\) grain-coarsening saturation across an unrefined three-cycle solutionizing study in \SI{7.5}{\s} without a single reference label. Where conventional iterative refinement remains desired, initializing from the encoder's predictions accelerates convergence fivefold across every run. Together, neural speed and symbolic physics convert entire in-situ diffraction campaigns from partially analyzed frame sequences into complete, physically verified kinetic records without refining a single frame by hand.

Achieving this synergy requires more than pairing a neural network with simulated data. In conventional machine learning for diffractometry, the physical simulator generates training labels and then disappears, leaving a black-box network that requires labeled real data to transfer and offers no physical guarantee on unseen measurements. Conversely, an iterative forward model alone requires starting values and manual supervision across rapid transitions. Both failure modes disappear only when one exact, differentiable symbolic model governs every stage~-- generating the synthetic corpus, shaping the training loss, verifying every prediction, and driving label-free adaptation on experimental data. Crucially, this forward model must be both differentiable end-to-end and numerically faithful to the crystallographic equations of Rietveld refinement (Table~\ref{tab:decoder}): Standalone refinement packages compute derivatives for least-squares fits but cannot backpropagate gradients into neural weights, whereas an approximate surrogate would inject its own systematic misfit, corrupt label-free adaptation, and blur the separation between forward-model physics and parameter error. Embedding the exact Rietveld physics directly inside the learning loop is what turns the forward model from an offline data generator into a live physical arbiter.

This paradigm extends beyond \tisf\ and X-ray powder diffraction to any characterization technique governed by an explicit, differentiable forward model of the measurement. That requirement defines both the boundary and the reach of the approach: Where no adequate physical forward model exists, a symbolic decoder cannot verify predictions. However, wherever measurement physics can be expressed in differentiable form, simulation-only pretraining and label-free experimental adaptation apply directly. Immediate candidates that share closely related forward models of kinematical diffraction include (i)~neutron diffractometry, (ii)~SAXS (small-angle X-ray scattering), (iii)~reflectometry, (iv)~XAS (X-ray absorption spectrometry). Extending the forward model to dynamical diffraction can extend the approach to electron diffractometry and, by the Fourier-transform relationship between wavefunctions in the diffraction and image plane of an electron lens in a transmission electron microscope, to HRTEM (high-resolution transmission electron microscopy) images. This connects the current approach to older ``quantitative'' HRTEM, which refines projected atomistic structures by iterative matching of simulated and experimental HRTEM images~\cite{ernst-2002}. Across modern synchrotron, neutron, and electron-microscopy facilities, detectors stream data orders of magnitude faster than manual refinement can follow. Coupling neural encoders with exact differentiable physics provides a general blueprint for turning raw high-rate instrument streams into physically verified science at native detector speed.

\section*{Acknowledgment}

This work was based upon research in the Materials Data Science for Stockpile Stewardship Center of Excellence (MDS$^3$-COE), and supported by the Department of Energy's National Nuclear Security Administration under award DE-NA0004104. 
This work made use of the High Performance Computing Resource in the Core Facility for Advanced Research Computing at Case Western Reserve University, and equipment supported by National Science Foundation award NSF-2117439. 

We would like to sincerely thank Bonnie C. Whitney, Anthony G. Spangenberger, Daniel J. Savage, Donald W. Brown, Dale T. Carver, Amlan Das, Katherine S. Shanks, and Diana A. Lados for providing the experimental data and corresponding labels used in this work.

\textit{Abridged Legal Disclaimer}: The views expressed herein do not necessarily represent the views of the U.S. Department of Energy or the United States Government.

\section*{Author Contributions}
R.M. conceptualized the study (together with O.D., F.E., R.H.F., and M.A.W.), developed the methodology (together with O.D.), performed all simulations, conducted all experiments, carried out the formal analysis, produced all visualizations, and wrote the original draft. O.D. contributed to conceptualization, and reviewed and edited the manuscript. F.E. contributed to conceptualization, and reviewed and edited the manuscript. R.H.F. contributed to conceptualization, acquired funding, and reviewed and edited the manuscript. M.A.W. contributed to conceptualization and reviewed and edited the manuscript. 

\section*{Competing interests}
The authors declare no competing interests.

\section*{Declaration of AI-Assisted Technologies}
During the preparation of this work, the authors used AI-assisted coding and writing tools to support software refactoring, code verification, and manuscript editing. After using these tools, the authors independently reviewed, verified, and edited all scientific analyses, physical derivations, simulations, and manuscript content, and take full responsibility for the published work.

\section*{Data Availability}

The synthetic training corpus and accompanying knowledge graphs generated in this study will be made publicly available upon publication. The experimental diffractogram datasets are available from the corresponding authors upon reasonable request.

\section*{Code Availability}

The source code for the differentiable symbolic decoder, neural encoder, corpus generation, and evaluation scripts will be made publicly available upon publication.

\bibliographystyle{unsrtnat}
\bibliography{references}

\end{document}